\documentclass[11pt,letterpaper]{article}

\usepackage[margin=1in]{geometry}
\newcommand{\codeavailability}{The CS2 inference code and checkpoint download instructions are available at \url{https://github.com/lugia-xiao/CS2}. We will release the full code and versioned model checkpoints upon acceptance.}
\usepackage[T1]{fontenc}
\usepackage{lmodern}
\usepackage{microtype}
\usepackage{amsmath,amssymb,mathtools,bm}
\usepackage{booktabs,tabularx,array,longtable,multirow}
\usepackage{enumitem,placeins,float,graphicx,xcolor}
\usepackage{tikz}
\usetikzlibrary{arrows.meta,calc,positioning}
\usepackage{listings,natbib,xurl}
\usepackage{hyperref}
\usepackage[nameinlink,capitalise]{cleveref}
\hypersetup{colorlinks=true,linkcolor=blue!55!black,citecolor=blue!55!black,urlcolor=blue!55!black}
\newsavebox{\manuscripttablebox}
\newlength{\manuscriptlongtablewidth}
\newenvironment{fittabular}[1]{%
  \begin{lrbox}{\manuscripttablebox}\begin{tabular}{#1}%
}{%
  \end{tabular}\end{lrbox}%
  \ifdim\wd\manuscripttablebox>\linewidth
    \resizebox{\linewidth}{!}{\usebox{\manuscripttablebox}}%
  \else\usebox{\manuscripttablebox}\fi
}
\crefname{appendix}{Appendix}{Appendices}
\Crefname{appendix}{Appendix}{Appendices}
\crefname{subappendix}{Appendix}{Appendices}
\Crefname{subappendix}{Appendix}{Appendices}
\crefname{table}{Table}{Tables}
\crefname{figure}{Figure}{Figures}
\crefname{equation}{Eq.}{Eqs.}
\Crefname{equation}{Eq.}{Eqs.}
\newcommand{\dd}{\,\mathrm{d}}
\newcommand{\Ssrc}{\mathcal{S}}
\newcommand{\Ttgt}{\mathcal{T}}
\newcommand{\Rthree}{\mathbb{R}^{3}}
\newcommand{\eone}{\mathbf{e}_1}
\newcommand{\Qsrc}{Q_{\mathrm{source}}}
\newcommand{\Qtgt}{Q_{\mathrm{target}}}

\newcommand{\Green}{G}
\newcommand{\auc}[2]{\ensuremath{#1\,{\pm}\,#2}}
\newcommand{\papertitle}{Teaching Large Language Models Spatial Intercellular Regulatory Relationships}
\hypersetup{pdftitle={\papertitle},pdfauthor={Xiao Xiao, Shiyang Zhang, Sizhuang He, Jiashu He, Marissa Mao}}
\newcommand{\authorblock}[4]{%
  \begin{minipage}[t]{#1\linewidth}
    \raggedright\normalsize
    \textbf{#2}\\
    #3\\
    {\small\href{mailto:#4}{\textcolor{black}{\texttt{#4}}}}%
  \end{minipage}%
}
\newcommand{\paperauthor}{%
  \begin{minipage}{\textwidth}
    \setlength{\parindent}{0pt}%
    \authorblock{0.333}{Xiao Xiao}{Yale University}{xiao.xiao.xx244@yale.edu}%
    \authorblock{0.333}{Shiyang Zhang}{Yale University}{shiyang.zhang@yale.edu}%
    \authorblock{0.333}{Sizhuang He}{Yale University}{sizhuang.he@yale.edu}%
    
    \par\vspace{1.25em}%
    \authorblock{0.49}{Jiashu He}{University of Pennsylvania}{jiashuhe@seas.upenn.edu}%
    \authorblock{0.51}{Marissa Mao}{University of Michigan -- Ann Arbor}{maomy@umich.edu}%
  \end{minipage}%
}

\title{\bfseries Teaching Large Language Models\\Spatial Intercellular Regulatory Relationships}
\author{\makebox[\dimexpr\textwidth-2\tabcolsep\relax][c]{\paperauthor}}
\date{}
\begin{document}
\maketitle
\begin{abstract}
Interactions between neighboring cells shape gene expression and cellular function. Existing methods typically require dataset-specific training, so it remains unclear how well cell state--niche relationships generalize across gene panels, cell types, and tissues. We introduce CS2 (Cell Sentence Spatial), a large language model that predicts whether a target gene's expression is above or below the mean for cells of the same type in the same tissue section. CS2 represents each neighboring cell as a sentence encoding its gene expression profile, spatial position, and cell type. We assembled data on 11.5 million cells from 412 human tissue sections profiled with three spatial transcriptomics imaging technologies. Spatial post-training on 21 studies combined 898.7 million direct question--answer pairs with 423.8 million pairwise comparisons. We evaluated CS2 zero-shot on five held-out studies that included previously unseen organs, target genes, and cell types. CS2 achieved a pooled corrected AUROC of $0.818$ on labels selected for agreement with a study-specific niche model and $0.574$ on raw expression deviations. On matched validation entries with raw labels, zero-shot CS2 ($0.5754$) performed comparably to NCEM-MLP trained separately on each study ($0.5755$). These results show that CS2 learns cell state--niche relationships that transfer across human tissues and imaging technologies.

\end{abstract}
\section{Introduction}
\label{sec:introduction}
Cells within multicellular tissues are embedded in spatially organized microenvironments, where interactions with neighboring cells shape their molecular states and functional behaviors. Through ligand-receptor signaling, direct cell-cell contact, and extracellular matrix interactions, neighboring cells can modulate one another's transcriptional programs, contributing to substantial heterogeneity even among cells of the same type \citep{armingol2024diversification}. Understanding these cell state-niche relationships is therefore essential for characterizing how cellular identity and local microenvironment jointly determine cellular function. Imaging-based spatial transcriptomics (IST) provides a unique opportunity to study these relationships by measuring gene expression while preserving the spatial organization of individual cells within intact tissues.

\begin{figure*}[t]
\centering
\includegraphics[width=\textwidth]{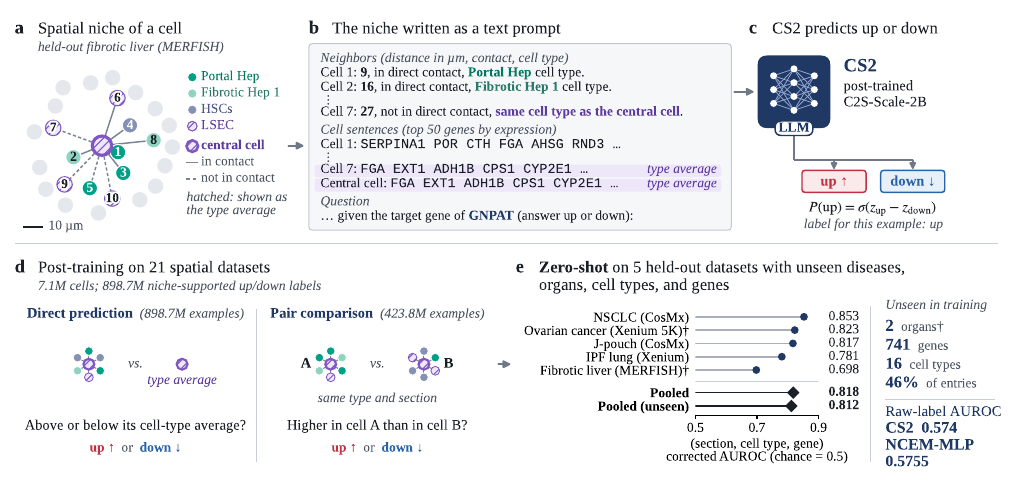}
\caption{\textbf{Overview of CS2.}
\textbf{(a)}~A central cell and its 10 nearest neighbors in a held-out liver section;
solid and dashed edges mark neighbors in and not in direct contact. Hatched cells are
seen only as their cell-type average.
\textbf{(b)}~The niche written as a text prompt: each neighbor's distance, contact,
cell type and top-50-gene cell sentence, then the target gene (excerpt; full prompt in
\cref{app:prompts}).
\textbf{(c)}~CS2, a post-trained C2S-Scale-2B, answers \emph{up} or \emph{down}
relative to the cell-type average.
\textbf{(d)}~Post-training combines direct prediction with pair comparison of two
same-type cells in different niches.
\textbf{(e)}~Zero-shot corrected AUROC on filtered labels for five held-out studies.
Unseen entries involve a gene never targeted or a cell type without its own detailed label in spatial post-training. Daggers mark unseen organs. The separate raw-label comparison shows zero-shot CS2 ($0.574$) and the validation score of NCEM-MLP trained per study ($0.5755$) (\cref{tab:zeroshot}).}
\label{fig:overview}
\end{figure*}

Learning intercellular regulatory networks through deciphering cell state-niche relationships has broad implications for understanding tissue development, homeostasis, and disease. During development, local cellular environments coordinate cell differentiation and tissue patterning, whereas in adult tissues, intercellular interactions help maintain tissue organization and physiological function. For example, in the intestinal stem cell niche, neighboring lymphatic endothelial cells maintain stem cell identity and restrict epithelial differentiation, as reflected by reduced expression of the enterocyte differentiation marker ALDOB \citep{niec2022lymphatics}. In disease, alterations in cellular neighborhoods can induce or sustain pathological cell states, contributing to disease progression. In pancreatic cancer, for instance, cancer-associated fibroblasts induce the downregulation of HLA-A in tumor cells, impairing antigen presentation and promoting immune evasion. Targeting fibroblast-mediated intercellular interactions can enhance the efficacy of immune checkpoint blockade in preclinical models \citep{feig2013targeting,yao2024extracellular}. Systematically characterizing how the cellular composition and molecular states of surrounding niches are associated with transcriptional variation in receiver cells may therefore provide a foundation for deciphering the intercellular regulatory networks underlying tissue function, understanding how these networks are disrupted or rewired in disease, and identifying potential therapeutic targets for modulating pathological cell states.

Several computational approaches have been developed to characterize spatial cell--cell interactions and their associated downstream transcriptional programs. NCEM models gene expression as a function of spatial neighborhood composition using graph neural networks \citep{fischer2023ncem}. HoloNet integrates spatial cell-type distributions, ligand--receptor interactions, and downstream gene expression to identify functional communication events \citep{li2023holonet}. NiCo and GITIII further investigate cell state--niche associations to identify potential extrinsic drivers of cellular heterogeneity and intercellular communication \citep{agrawal2024nico,xiao2026gitiii}. Recent spatial foundation models, including Nicheformer and Novae, have demonstrated the potential of large-scale pretraining to learn transferable spatial representations and support zero-shot spatial domain inference \citep{tejada2025nicheformer,blampey2025novae}. GITIII-scale further extends cell state--niche modeling through pan-cancer pretraining \citep{xiao2026gitiiiscale}. Meanwhile, LLMiniST and TissueNarrator demonstrate the potential of large language models (LLMs) for spatial niche identification and neighborhood-conditioned gene expression modeling, respectively \citep{wei2025llminist,liu2025tissuenarrator}. We know of no published non-LLM evaluation that combines zero-shot transfer to new studies, prediction of deviations from a cell-type mean and queries for genes never targeted during training. \Cref{app:related} discusses how these methods handle variation in gene panels and cell types.

Recent advances in biological language modeling suggest that LLMs provide a promising foundation for addressing this challenge. Cell2Sentence (C2S) represents single-cell transcriptomes as textual sequences of gene names ordered by expression levels, enabling pretrained LLMs to process and generate cellular expression profiles \citep{levine2024c2s}. Building on this framework, C2S-Scale demonstrates that large-scale training on transcriptomic data and biological text enables LLMs to perform diverse single-cell analysis tasks, including multicellular reasoning and perturbation response prediction \citep{rizvi2026c2sscale}. Its downstream spatial experiments further demonstrate the potential of C2S for learning spatial neighborhood relationships. More broadly, ProLLaMA and InstructProtein demonstrate that a pretrained general-purpose LLM can be adapted through continued pretraining and instruction tuning to support protein sequence generation and superfamily prediction \citep{lv2024prollama,wang2024instructprotein}. These advances motivate the use of LLMs to learn not only individual cellular expression programs, but also the relationships between cellular states and their spatial microenvironments.

We introduce CS2 (Cell Sentence Spatial), a language model that predicts whether a gene's expression in a cell is above or below its cell-type average from the surrounding niche (\cref{fig:overview}). CS2 reads gene names and cell-type annotations as text, so it can process new panels and annotations without changing its architecture. We make two contributions.

\begin{itemize}
\item \textbf{Learning spatial intercellular regulatory relationships with LLMs.}
To our knowledge, CS2 is the first spatially post-trained LLM to use a large multi-study corpus for zero-shot prediction of gene expression deviations from a cell-type baseline given the local niche. We formulate niche-associated gene up- and downregulation as context-conditioned question answering and post-train the model using 898.7 million labeled cell--gene entries and same-type cell-pair comparisons constructed from our curated collection of cell-type-annotated IST datasets.

\item \textbf{Zero-shot prediction of niche-associated gene regulation.}
We evaluate CS2 zero-shot on five held-out datasets that include organs, diseases, cell types and target genes unseen in spatial post-training. Across these studies, CS2 achieves a pooled corrected AUROC of $\auc{0.818}{0.001}$ on filtered labels. On raw labels, its zero-shot corrected AUROC of $\auc{0.574}{0.001}$ is close to the validation score of NCEM-MLP trained separately on each study ($0.5755$).

\end{itemize}

\section{Method}
\label{sec:method}

CS2 casts cell state--niche modeling as text completion. Given a cell's type and its spatial neighbors, the model answers whether a named gene is \emph{up}- or \emph{down}-regulated in that cell relative to its cell type.

\paragraph{Notation.}
A tissue section $s$ contains cells $i$ with coordinates $\mathbf{p}_i\in\mathbb{R}^2$ ($\mu$m), cell type $c_i$ and raw counts $u_{ig}$ for the genes $g$ of its panel. Let $x_{ig}=\log(1+10^4u_{ig}/\sum_{g'}u_{ig'})$ be the normalized expression and $\bar{x}_{scg}$ its mean over the type-$c$ cells of section $s$. The \emph{cell state}
\begin{equation}
  \delta_{ig}=x_{ig}-\bar{x}_{s(i)c_ig}
  \label{eq:state}
\end{equation}
is the deviation of cell $i$ from its type baseline. We seek a model that predicts the sign of the niche-driven part of $\delta_{ig}$ from $c_i$, the $k$ nearest neighbors of $i$ and the gene name $g$, \emph{without} seeing the expression of $i$.

\subsection{Dataset curation and preprocessing}
\label{sec:data}

\paragraph{Data collection.}
We use 28 public imaging-based spatial transcriptomics datasets of human tissue (10x Xenium, NanoString/Bruker CosMx, MERFISH/MERSCOPE), each with cell-type annotations from the original study (\cref{tab:datasets}). Very large studies contribute a subset of whole sections, which keeps neighborhoods intact while limiting their weight. The collection has 412 sections and 11.5M cells from 14 organ groups, spanning cancer, normal tissue and inflammatory, degenerative and fibrotic diseases. Gene names are harmonized to HGNC symbols. Cell-type labels are kept verbatim (950 distinct strings) because the model reads them as text (\cref{app:data}).

\paragraph{Cell-state labels.}
Raw expression deviations reflect intrinsic variation and measurement noise as well as spatial associations. A dedicated niche model explains only part of the held-out variance~\citep{xiao2026gitiii}. To enrich training labels for spatially predictable variation, we select entries in five steps (\cref{app:labels}).
\begin{enumerate}[label=(\alph*),leftmargin=1.5em,itemsep=0pt,topsep=2pt]
  \item \textbf{Niche model.} For each (dataset, gene panel), GITIII~\citep{xiao2026gitiii} predicts $\boldsymbol{\delta}_i$ from the 50 nearest neighbors. Cell $i$ and its same-type neighbors are visible only through the type average, so the prediction $\hat{\delta}_{ig}$ can use only the niche.
  \item \textbf{Niche dependence.} We retain a (cell type, gene) combination only if $\hat{\delta}_{ig}$ correlates positively with $\delta_{ig}$ on cells held out from fitting the niche model (one-sided test, Benjamini--Hochberg $q<0.05$).
  \item \textbf{Extremes.} Within a retained combination, the 30\% of cells with the highest (lowest) prediction become \emph{up} (\emph{down}) if the prediction is positive (negative); the rest are \emph{neutral}.
  \item \textbf{Consistency.} We discard \emph{up} calls with $\delta_{ig}<0$ and \emph{down} calls with $\delta_{ig}\geq0$.
  \item \textbf{Spillover.} Transcripts misassigned from adjacent cells inflate counts, so an \emph{up} call is dropped when the other-type cells among the three nearest neighbors together hold more than $2.4\times$ the central cell's count. Under idealized steady-state diffusion, a touching cell receives $5/12$ of a cell's signal, so a central count below $5/12$ of its neighbors' counts could be spillover alone (A detailed physical model that derives $5/12$ is provided in \cref{app:spill}).
\end{enumerate}
Of the $9.2\times10^{9}$ cell--gene entries, 2.9\% end up \emph{up}, 17.7\% \emph{down} and 25.8\% \emph{neutral}; the rest are discarded.

\paragraph{Splits.}
To measure zero-shot transfer, we split by \emph{dataset}, so no study contributes to both training and evaluation. Two datasets serve for validation (Crohn's disease, Xenium; diabetic kidney disease, CosMx) and five for testing (ovarian cancer, Xenium 5K; IPF lung, Xenium; J-pouch, CosMx; fibrotic liver, MERFISH; NSCLC, CosMx). CS2 is trained on the remaining 21 datasets (\cref{tab:split}). Labels of held-out datasets come from the same pipeline applied to those datasets alone, and CS2 never sees their expression during training (\cref{app:data}).

The test set is out of distribution on several axes (\cref{tab:heldout,tab:celltypes}). Ovary and liver are unseen organs, and the unseen diseases include fibrotic liver disease. Of the 5{,}772 test genes, 741 were unseen as prediction targets during spatial post-training. Of the 38 detailed test cell types, 16 were unseen at that annotation level. In total, 46.4\% of the entries of the test cell-by-gene matrices involve an unseen gene or cell type (9.2\% an unseen gene, 42.2\% an unseen cell type).

\begin{table}[t]
\centering
\caption{Dataset-level split. Entries count cell--gene pairs labeled up or down before excluding single-class groups from corrected AUROC.}
\label{tab:split}
\small
\setlength{\tabcolsep}{4pt}
\begin{fittabular}{@{}lrrrrr@{}}
\toprule
Split & Datasets & Sections & Cells & Genes & Entries \\
\midrule
Train        & 21 & 334 & 7.11M & 11{,}486 & 898.7M \\
Validation   & 2  & 22  & 1.11M & 1{,}273  & 140.2M \\
Test         & 5  & 56  & 3.30M & 5{,}772  & 864.4M \\
\bottomrule
\end{fittabular}
\end{table}

\subsection{Cell sentence transformation}
\label{sec:sentences}

\paragraph{Cell sentences.}
Following Cell2Sentence~\citep{levine2024c2s} and C2S-Scale~\citep{rizvi2026c2sscale}, we write a cell as a \emph{cell sentence}: its expressed genes ordered by decreasing expression and truncated to the top $L=50$. Counts are small integers, so many genes of a cell tie in expression. Tied genes are ordered at random among themselves (with a fixed seed for reproducibility), so that no gene is favored by, e.g., its alphabetical position. Because genes enter by name rather than as indices into a fixed panel, one model can read any gene panel and be queried about any gene. Cell types also enter as free text, so new annotations need no new parameters. We use $L=50$, shorter than the sentences of C2S-Scale, so that a pair prompt with 21 cells fits the 8{,}192-token context. For each section and cell type we also write a \emph{type-average sentence}, which ranks genes by $\bar{x}_{scg}$.

\paragraph{Spatial context as text.}
A prompt for central cell $i$ lists its $k=10$ nearest neighbors in the section, nearest first. Each neighbor is given with its distance in $\mu$m, whether it is \emph{in direct contact} with $i$ (an edge of the section's Delaunay triangulation, a standard proxy for adjacency), its cell type and its sentence.

\paragraph{What the model does not see.}
Two masking rules ensure that the prompt can only be answered from the niche. (i)~The central cell's own sentence would reveal the label, so it is replaced by the type-average sentence. This conveys exactly the baseline against which \emph{up} and \emph{down} are defined. (ii)~Neighbors of the central type are also shown as the type average. Same-type cells in the same neighborhood experience the same niche and thus tend to share the central cell's up- and down-regulation pattern. Their profiles would leak the label, and the model could copy it instead of learning how \emph{other} cell types shape the cell. The niche model that generates the labels hides these cells in the same way, following GITIII~\citep{xiao2026gitiii}. \Cref{tab:prompt-info} summarizes what a prompt contains; templates and a full example are in \cref{app:prompts}.

\subsection{Post-training tasks}
\label{sec:tasks}

\paragraph{Base model.}
We fully fine-tune C2S-Scale-2B~\citep{rizvi2026c2sscale}. It is a Gemma-2 decoder~\citep{gemmateam2024gemma2} with 2.6B parameters and an 8{,}192-token context, pretrained on cell sentences of more than 50M cells and on biological text. Because the model already reads transcriptomes as text, post-training can concentrate on spatial relations.

\paragraph{Task 1: direct prediction.}
Given the prompt of cell $i$ and a gene $g$, the model answers \texttt{up} or \texttt{down} using the cellular neighborhood information: is $g$ above or below the type baseline in this cell? Each \emph{up} or \emph{down} entry of \cref{sec:data} is one example. The task is simple and matches the question asked at inference. However, it can be solved in part without reading the niche, by learning gene- and type-specific base rates; for example, most entries of a sparsely detected gene are \emph{down}.

\paragraph{Task 2: pair comparison.}
To remove this shortcut, the second task asks a question that only the niche can answer. Take two cells $A$ and $B$ of the same type on the same section, but in different niches: does the niche of $A$ lead to higher expression of gene $g$ than the niche of $B$? The prompt lists the neighbors of both cells and one shared type-average sentence, and the answer is \texttt{up} if $A$ is higher and \texttt{down} if $B$ is higher. Gene, cell type, section and baseline are identical for the two cells, and their order is random, so a predictor that ignores the neighborhoods is at chance. Concretely, $A$ is higher if its label ranks above that of $B$ in the order $\textit{down}\prec\textit{neutral}\prec\textit{up}$. We require $A$ to be labeled \emph{up} or \emph{down} and $B$ to have a different label. We skip the pair for gene $g$ whenever the two cells have equal normalized expression of $g$, including when neither cell detects it. For pairs involving a \emph{neutral} cell, the training answer follows the label order defined above. Each cell is paired with up to two partners, chosen from random same-type candidates to cover as many of its labeled genes as possible. In total, 47\% of direct examples also appear in a pair (\cref{app:training}).

\paragraph{Objective.}
Let $q_e$ be the prompt and closing line of example $e$ and $a_e\in\{\texttt{up},\texttt{down}\}$ its answer. We minimize a weighted cross-entropy over the full vocabulary on the answer and the end-of-sequence token:
\begin{equation}
\begin{aligned}
  \mathcal{L}(\theta)&=\frac{1}{|\mathcal{B}|}\sum_{e\in\mathcal{B}} w_e\,\ell_e(\theta),\\
  \ell_e(\theta)&=-\tfrac12\log\!\big[p_\theta(a_e\,|\,q_e)\,\\
  &\qquad\qquad p_\theta(\texttt{<eos>}\,|\,q_e,a_e)\big],
\end{aligned}
\label{eq:loss}
\end{equation}
where $\mathcal{B}$ holds the direct and pair examples of one optimizer step. Keeping the full vocabulary leaves the model a valid language model. The weights are
\begin{equation}
  w_e=\begin{cases}
    N_d/(2N_{d,a_e}) & \text{direct, dataset } d,\\
    2 & \text{pair, \emph{up} vs.\ \emph{down}},\\
    1 & \text{pair with a \emph{neutral} cell},
  \end{cases}
  \label{eq:weights}
\end{equation}
where $N_{d,a}$ counts the direct examples of dataset $d$ with answer $a$ and $N_d=N_{d,\text{up}}+N_{d,\text{down}}$. Direct labels are 84\% \emph{down}, so an unweighted loss would reward always answering \emph{down}. The direct weight therefore up-weights the rarer answer of each dataset: the $N_{d,\text{up}}$ up examples of dataset $d$ together receive weight $N_d/2$, and so do its down examples. For instance, if 16\% of a dataset's labels are \emph{up}, each up example has weight $1/(2\cdot0.16)\approx3.1$ and each down example $1/(2\cdot0.84)\approx0.6$. Both answers thus carry equal weight within every dataset, while the dataset's total weight stays $N_d$, so larger datasets still contribute more. Pairs whose cells lie on opposite sides of the baseline (\emph{up} vs.\ \emph{down}) are the clearest contrasts and count twice as much as pairs with a \emph{neutral} cell. At inference, $P(\textit{up})=\sigma(z_{\texttt{up}}-z_{\texttt{down}})$ from the answer logits.

\paragraph{Training.}
Each optimizer step covers about 8.7k central cells (1.65M examples), drawn in groups of 8 cells from 4 datasets so that every step mixes many studies. We use AdamW~\citep{loshchilov2019adamw} with layer-wise learning-rate decay~\citep{howard2018ulmfit}, which changes lower layers less and so preserves the pretrained gene representations. Every 100 steps we evaluate the direct and pair tasks on the validation set and retain the checkpoint with the best combined score (\cref{app:training}). Training stops early after three consecutive scores more than 0.003 below the best; the tolerance and the patience keep evaluation noise from ending training too soon. Hyperparameters, batching and gradient accumulation are given in \cref{app:training}.

\paragraph{Efficient post-training.}
The examples of one cell share a long prompt (about 2k tokens for direct, 4k for pair) and differ only in a closing line of about 15 tokens that names one of its, on average, 128 target genes. We therefore encode each prompt once and append all its closing lines (\emph{prefix sharing}; \citealp{wang2024prefixsharing}). A block-sparse attention mask lets each closing line attend only to its own prompt and to itself, so every example is computed exactly as if it had its own copy of the prompt. With many prompts packed per sequence~\citep{krell2021packing}, this cuts the processed tokens 39-fold. We use FlexAttention~\citep{dong2024flexattention} with compiled layers~\citep{ansel2024pytorch2}. End-to-end throughput on B200 GPUs with FlashAttention-4~\citep{zadouri2026flashattention4} is $2.7\times$ that on H200 GPUs with Triton. For background on FlashAttention, see \citet{dao2022flashattention,shah2024flashattention3}. One full training epoch takes $1.0\times10^{21}$ FLOPs ($7.6\times10^{10}$ tokens), or about 1{,}310 H200 GPU-hours. Details, exactness checks and the compute accounting are in \cref{app:efficiency}.

\section{Results}
\label{sec:results}

\subsection{Evaluation by corrected AUROC}
\label{sec:metrics}

We ask whether CS2 can distinguish cells of the same type in the same tissue section that differ in the direction of expression of a given gene. For each cell $i$ and target gene $g$, we score the direct prediction task (\cref{sec:tasks}) by the difference between the two answer logits from a single forward pass,
\begin{equation}
s_{ig} = \mathrm{logit}_{ig}(\texttt{ up}) - \mathrm{logit}_{ig}(\texttt{ down}).
\label{eq:margin}
\end{equation}
A higher score favors upregulation. Ranking entries across genes, cell types or sections could reward a model for learning differences in their baseline frequencies of upregulation. We therefore compare scores only within groups $h=(\text{section},\text{cell type},\text{gene})$.

For each group containing both labels, let $P_h$ and $N_h$ be the cells labeled \emph{up} and \emph{down}, respectively. The area under the receiver operating characteristic curve (AUROC) for this group is the fraction of up--down pairs that CS2 ranks correctly, with half credit for ties. We average these AUROCs by the number of eligible entries in each group,
\begin{equation}
\begin{gathered}
 A_h = \frac{\displaystyle\sum_{i\in P_h}\sum_{j\in N_h}
   \left[\begin{gathered}\mathbf{1}(s_{ig}>s_{jg})\\
     {}+\tfrac12\mathbf{1}(s_{ig}=s_{jg})\end{gathered}\right]}
 {|P_h|\,|N_h|},\\
 \mathrm{corrected\ AUROC} = \frac{\sum_h m_h A_h}{\sum_h m_h},
 \\
 m_h =|P_h|+|N_h|.
\end{gathered}
\label{eq:corrected}
\end{equation}
Groups with only one class (e.g., in a section, all cells of cell type $A$'s gene $B$'s expressions are constant) contribute no weight. For a pooled result, the sums run over all eligible groups in the five datasets, so each dataset contributes in proportion to its eligible entries. A random predictor scores $0.5$. We repeated spatial post-training with three random seeds. We evaluated each selected checkpoint on the same test data and report the mean $\pm$ standard deviation (SD) of the three scores. For later prompt ablations, we used the same three CS2 checkpoints.

\paragraph{Filtered and raw labels.}
We score the same frozen CS2 checkpoints against two sets of labels using \cref{eq:corrected}. For \emph{filtered} labels, we fit GITIII within each held-out study and retain extreme predictions that agree with the observed deviation and pass the spillover rule (\cref{app:labels}). Eligible entries can include cells used to fit GITIII. To test transfer without this selection, we derive \emph{raw} labels directly from normalized expression relative to the section-specific cell-type mean (\cref{eq:state}). This evaluation uses neither GITIII predictions nor the spillover filter. CS2 receives no parameter updates on either evaluation.

\paragraph{Seen and unseen entries.}
An entry is \emph{unseen} if spatial post-training never targeted its gene or lacked a distinct label for its detailed cell type (\cref{tab:heldout,tab:celltypes}). This definition covers $46.4\%$ of the full test matrices before filtering. We compute the corrected AUROC separately for seen and unseen entries as well as for all entries.

\begin{table*}[t]
\centering
\caption{Corrected AUROC for zero-shot CS2 and dataset-specific models. CS2 scores are means $\pm$ SD across three training seeds. GITIII and NCEM scores are means $\pm$ SD over three training/validation splits per study, using raw validation labels at the best epoch (\cref{app:ceiling}). Entry counts (millions) give the number of filtered up/down labels or raw cell--gene pairs before excluding single-class groups. Unseen percentages refer to the full matrices. Pooled scores weight groups by eligible entries (\cref{eq:corrected}).}
\label{tab:zeroshot}
\footnotesize
\setlength{\tabcolsep}{3.6pt}
\renewcommand{\arraystretch}{1.06}
\begin{fittabular}{@{}lrrrrrr@{}}
\toprule
Study & Ovarian cancer & IPF lung & J-pouch & Fibrotic liver & NSCLC & \textbf{Pooled} \\
Platform & Xenium 5K & Xenium & CosMx & MERFISH & CosMx & \\
Unseen (\%) & 58.4 & 15.1 & 2.2 & 93.4 & 39.2 & 46.4 \\
\midrule
\multicolumn{7}{@{}l}{\emph{Filtered labels, zero-shot}}\\
Entries (M) & 378.0 & 99.3 & 88.8 & 60.2 & 238.1 & 864.4 \\
CS2, all & \auc{0.823}{0.001} & \auc{0.781}{0.001} & \auc{0.817}{0.002} & \auc{0.698}{0.002} & \auc{0.853}{0.001} & \auc{0.818}{0.001} \\
CS2, seen & \auc{0.825}{0.002} & \auc{0.779}{0.001} & \auc{0.817}{0.002} & \auc{0.692}{0.006} & \auc{0.852}{0.001} & \auc{0.823}{0.001} \\
CS2, unseen & \auc{0.822}{0.002} & \auc{0.788}{0.002} & \auc{0.803}{0.009} & \auc{0.699}{0.002} & \auc{0.854}{0.002} & \auc{0.812}{0.001} \\
\midrule
\multicolumn{7}{@{}l}{\emph{Raw labels, zero-shot}}\\
Entries (M) & 2{,}074.1 & 411.1 & 343.4 & 182.4 & 740.4 & 3{,}751.4 \\
CS2, all & \auc{0.576}{0.001} & \auc{0.580}{0.001} & \auc{0.563}{0.001} & \auc{0.539}{0.001} & \auc{0.581}{0.001} & \auc{0.574}{0.001} \\
CS2, seen & \auc{0.579}{0.002} & \auc{0.581}{0.001} & \auc{0.563}{0.001} & \auc{0.535}{0.002} & \auc{0.581}{0.001} & \auc{0.577}{0.001} \\
CS2, unseen & \auc{0.574}{0.001} & \auc{0.570}{0.001} & \auc{0.544}{0.005} & \auc{0.540}{0.001} & \auc{0.582}{0.001} & \auc{0.571}{0.001} \\
\midrule
\multicolumn{7}{@{}l}{\emph{Raw labels, models separately trained on each dataset and scored on the validation split}}\\
GITIII
& \auc{0.6284}{0.0001}
& \auc{0.6078}{0.0003}
& \auc{0.5828}{0.0008}
& \auc{0.5967}{0.0001}
& \auc{0.5989}{0.0001}
& \auc{0.6141}{0.0001} \\

NCEM-linear
& \auc{0.5527}{0.0003}
& \auc{0.5662}{0.0003}
& \auc{0.5338}{0.0004}
& \auc{0.5313}{0.0011}
& \auc{0.5363}{0.0000}
& \auc{0.5473}{0.0003} \\

NCEM-MLP
& \auc{0.5905}{0.0017}
& \auc{0.5684}{0.0004}
& \auc{0.5520}{0.0014}
& \auc{0.5509}{0.0019}
& \auc{0.5563}{0.0000}
& \auc{0.5755}{0.0010} \\

NCEM-GCN
& \auc{0.5939}{0.0011}
& \auc{0.5752}{0.0005}
& \auc{0.5533}{0.0007}
& \auc{0.5602}{0.0021}
& \auc{0.5637}{0.0003}
& \auc{0.5801}{0.0005} \\
\bottomrule
\end{fittabular}
\end{table*}

\subsection{CS2 enables zero-shot prediction of cell state--niche relationships}
\label{sec:zeroshot}

We applied CS2 to each held-out dataset using each dataset's own gene panel and cell-type annotations. Across the five studies, the pooled corrected AUROC on filtered labels was $\auc{0.818}{0.001}$, ranging from $0.698$ in fibrotic liver to $0.853$ in non-small cell lung cancer (NSCLC) (\cref{tab:zeroshot}). The pooled score was $0.823$ for seen entries and $0.812$ for unseen entries.

\begingroup
\clubpenalties 3 10000 10000 0\relax
\paragraph{Transfer to raw expression deviations.}
CS2 scored above chance on raw labels in all five studies, from $0.539$ in fibrotic liver to $0.581$ in NSCLC. Omitting any one test study left the equal-weight mean raw AUROC above $0.56$ (\cref{app:ceiling}). Raw AUROC was $\auc{0.574}{0.001}$ overall and $0.571$ on unseen entries. For fixed CS2 checkpoints, restricting evaluation to filtered entries raised AUROC by $0.244$ ($0.574$ to $0.818$). Even CS2 trained on raw labels showed a $0.210$ gap ($0.570$ to $0.780$, \cref{tab:ablation}). Thus $0.818$ describes ranking on a subset selected for predictable variation. The gaps reflect all selection steps, including GITIII agreement and spillover removal.
\par\endgroup

\paragraph{Comparison with dataset-specific models.}
Each baseline used 80\% of each study for fitting and 20\% for checkpoint selection and scoring. CS2 used neither split for training or model selection. On raw labels, zero-shot CS2 across all eligible entries ($0.574$) scored close to the validation AUROC of NCEM-MLP ($0.5755$), below NCEM-GCN ($0.5801$) and above NCEM-linear ($0.5473$). GITIII scored highest in every study ($0.6141$ pooled). On identical validation cell--gene entries, CS2 scored $0.5754$ and NCEM-MLP $0.5755$ (\cref{tab:allcellbaselines}). CS2 exceeded all three NCEM variants in IPF lung, J-pouch and NSCLC.

\subsection{Case study on the fibrotic liver and the ovarian cancer datasets}
\label{sec:casestudy}

We examined a fibrotic liver section (MERFISH, 317 genes, 124{,}154 cells) and an ovarian cancer section (Xenium Prime, 5{,}101 genes, 406{,}611 cells) \citep{10xgenomics2024ovarian,watson2025liver}. Neither organ was represented in spatial post-training. Hepatocytes and ovarian carcinoma cells were both unseen at the detailed cell-type level (\cref{tab:celltypes}). To illustrate transfer to each cell type, we selected two seen and two unseen target genes for their relevance to the disease and their biological roles in the affected organ. \Cref{fig:casestudy} in \cref{app:casestudy} compares predictions with filtered labels at all labeled locations. Each gene score is a point estimate for one section and cell type ($A_h$ in \cref{eq:corrected}).

\paragraph{Hepatocytes in fibrotic liver.}
The two genes unseen during model training, \textit{ALDH6A1} and \textit{ACMSD}, both scored $0.82$. Their maps show similar regions of downregulation in the lower left of the section. \textit{ALDH6A1} encodes a mitochondrial enzyme involved in valine breakdown. In human liver, its expression was lower in patients with advanced fibrosis due to steatohepatitis than in healthy controls \citep{chen2023smoothened}. ACMSD limits de novo NAD$^+$ synthesis in hepatocytes. Inhibiting this enzyme increased hepatic NAD$^+$ and reduced fibrosis in a mouse model of steatohepatitis \citep{liu2025acmsd}.

The two seen targets, \textit{EPHX1} ($0.84$) and \textit{CTSB} ($0.82$), link lipid metabolism and hepatocyte injury to fibrosis. EPHX1 hydrolyzes lipid epoxides, and its hepatic expression was higher in patients with advanced fibrosis \citep{ikenaga2026ephx1}. \textit{CTSB} encodes the lysosomal protease cathepsin~B. In mice with cholestatic liver injury, inactivating cathepsin~B reduced hepatocyte apoptosis and collagen deposition \citep{canbay2003cathepsin}.

\paragraph{Carcinoma cells in ovarian cancer.}
CS2 scored $0.92$ and $0.93$ for the unseen targets \textit{PLXNB1} and \textit{NUS1}, respectively. Silencing \textit{PLXNB1}, which encodes the semaphorin receptor plexin-B1, reduced migration and invasion in ovarian cancer cells \citep{ye2010plexin}. \textit{NUS1} supports dolichol synthesis and protein N-glycosylation \citep{harrison2011ngbr}. One way this process contributes to ovarian tumor cell adhesion is through N-glycans on MUC16, which enable binding to mesothelin \citep{gubbels2006mesothelin}.

The seen genes \textit{DDR1} ($0.95$) and \textit{HIF1A} ($0.91$) illustrate distinct spatial patterns. Upregulation of \textit{DDR1} clustered in the lower left of the section, whereas \textit{HIF1A} upregulation was more prominent centrally. DDR1 is a collagen receptor implicated in ovarian cancer cell invasion and cisplatin resistance \citep{wu2025ddr1}. \textit{HIF1A} encodes the oxygen-sensitive transcription factor subunit HIF-1$\alpha$, whose protein abundance correlated with VEGF expression in epithelial ovarian tumors \citep{wong2003vegf}. The maps show the direction of transcript deviations within each cell type. They cannot establish receptor activation or local oxygen tension.

\subsection{Ablation study and data scaling}
\label{sec:ablation}

\begin{table*}[t]
\centering
\caption{Ablations and data scaling on filtered and raw labels. Scores are pooled across the five test studies. We report mean $\pm$ SD across three training seeds for spatially post-trained models and means alone for the two models without spatial post-training. Prompt changes use the frozen CS2 checkpoints. Both training ablations use the same 21 datasets as full CS2.}
\label{tab:ablation}
\small
\setlength{\tabcolsep}{5pt}
\renewcommand{\arraystretch}{1.08}
\begin{fittabular}{@{}llrr@{}}
\toprule
& & \multicolumn{2}{c}{Corrected AUROC} \\
\cmidrule(l){3-4}
Experiment & Condition & Filtered & Raw \\
\midrule
Reference & \textbf{CS2} (21 datasets, $k=10$) & \auc{0.818}{0.001} & \auc{0.574}{0.001} \\
\midrule
Neighbor information & No cell-type names & \auc{0.817}{0.001} & \auc{0.575}{0.001} \\
& No cell sentences & \auc{0.743}{0.001} & \auc{0.551}{0.000} \\
& No contact flags & \auc{0.733}{0.001} & \auc{0.558}{0.001} \\
& Blank neighbors (control) & \auc{0.499}{0.001} & \auc{0.500}{0.000} \\
\midrule
Number of neighbors & $k=5$ & \auc{0.798}{0.001} & \auc{0.568}{0.001} \\
& $k=2$ & \auc{0.762}{0.001} & \auc{0.559}{0.001} \\
& $k=1$ & \auc{0.724}{0.001} & \auc{0.551}{0.001} \\
\midrule
Data scaling & 14 datasets (476.3M entries) & \auc{0.801}{0.004} & \auc{0.576}{0.002} \\
& 7 datasets (134.3M entries) & \auc{0.797}{0.001} & \auc{0.570}{0.000} \\
& 4 datasets (68.4M entries) & \auc{0.787}{0.001} & \auc{0.568}{0.000} \\
\midrule
& No scRNA-seq pretraining (Gemma 2 2B) & \auc{0.775}{0.001} & \auc{0.565}{0.000} \\
& No training-label filtering & \auc{0.780}{0.001} & \auc{0.570}{0.000} \\
\midrule
No spatial post-training & C2S-Scale-Gemma-2-2B & 0.500 & 0.500 \\
& Gemma 2 2B & 0.499 & 0.500 \\
\bottomrule
\end{fittabular}
\end{table*}

\paragraph{Neighbor information.}
Removing neighbor gene lists while retaining cell types, distances and contact flags lowered raw AUROC from $0.574$ to $0.551$ (\cref{tab:ablation}). This suggests that neighboring cells' expression profiles add predictive information beyond cell-type composition and spatial geometry. On raw labels, the drop exceeded that from removing contact flags ($0.023$ vs.\ $0.016$). On filtered labels, removing contact flags produced the larger drop ($0.085$ vs.\ $0.075$). Omitting cell-type names changed each score by only $0.001$. For each of the three full CS2 checkpoints, we blanked all ten neighbors at inference, retaining the central cell type, its type-average sentence and the target gene (\cref{app:ablationprompts}). Scores were near chance on both raw ($0.500$) and filtered labels ($0.499$).

\paragraph{Number of neighbors.}
The five nearest neighbors captured most of the gain from one to ten neighbors on both raw ($0.017$ of $0.023$) and filtered labels ($0.074$ of $0.094$).

\paragraph{Pretraining and training labels.}
Without spatial post-training, C2S-Scale and Gemma~2 2B both scored $0.500$ on raw labels. Under the same 21-study post-training schedule (\cref{app:ablationprompts}), starting from Gemma~2 2B without single-cell pretraining reduced raw AUROC by $0.009$ and filtered AUROC by $0.043$. With the evaluation entries fixed within each column of \cref{tab:ablation}, training with GITIII agreement and spillover filtering improved raw AUROC by $0.004$ ($0.570$ to $0.574$) and filtered AUROC by $0.038$ ($0.780$ to $0.818$). The gain was largest when training and evaluation used the same selection rules.

\paragraph{Data scaling.}
Filtered AUROC rose from $0.787$ to $0.818$ as the training set grew from 4 to 7, 14 and 21 studies, improving at each step. The corresponding raw scores were $0.568$, $0.570$, $0.576$ and $0.574$. The final expansion yielded the largest gain on filtered labels ($0.017$) and no further gain on raw labels. Tissue composition, the number of labeled entries and the amount of computation also varied across runs (\cref{app:scalingdata,app:scalingcompute}).

\section{Conclusion}
\label{sec:conclusion}

CS2 predicts variation in gene expression associated with a cell's spatial neighborhood across studies with different panels and annotations. With no study-specific fine-tuning, CS2 reaches a pooled corrected AUROC of $\auc{0.818}{0.001}$ against filtered labels and $\auc{0.574}{0.001}$ against raw expression deviations. On filtered labels, performance improves at each increase in training set size.

\paragraph{Limitations.}
CS2 identifies neighborhoods associated with expression changes within a cell type. Shared tissue conditions can produce the same pattern as direct signaling. For example, the ovarian \textit{DDR1} map identifies a region where carcinoma cells express more \textit{DDR1} than their type average. This pattern motivates a hypothesis about local regulation. Even when a single neighbor predicts the deviation, attributing it to signaling from that cell requires perturbation evidence.

Holding out five studies tests transfer across panels and tissues. Variation across CS2 training seeds leaves donor-to-donor uncertainty unmeasured. The ablations quantify the contributions of single-cell pretraining and spatial post-training. Isolating the benefit of the LLM architecture would require training a non-LLM on the same corpus and task. Compute constraints limited further data scaling and precluded post-training the 27B C2S-Scale model \citep{rizvi2026c2sscale}.

\section{Code and data availability}
\label{sec:availability}

\Cref{tab:datasets} lists the public datasets, their sources and original publications. \codeavailability

\section*{Impact Statement}
CS2 could help researchers prioritize hypotheses about how local tissue environments relate to gene expression. Spatial associations can also arise from shared cell states or measurement artifacts. Treating a prediction as evidence that one cell regulates another could misdirect follow-up experiments. Performance varies across tissues, and scores on filtered labels can overstate what users should expect on unfiltered measurements. Researchers should validate predictions in the relevant tissue before drawing biological conclusions. The model has not been evaluated for clinical decisions. Reuse of human tissue data should respect donor privacy, consent and data-use restrictions.

\section*{AI Disclosure Statement}
The authors used generative AI tools to assist with writing and debugging portions of the experimental code, including implementation of flash attention and prefix sharing, and debugging suggestions. All AI generated code was reviewed, tested, and modified by the authors as necessary. The authors verified the correctness of the final implementation and take full responsibility for the reported experimental results.

\section*{Author Contributions and Version Statement}
All intellectual and scientific contributions to the work presented in this version, including conceptualization, methodological development, software implementation, experimental design and execution, data analysis, interpretation, and manuscript preparation, were made by the listed authors. All project-specific computational and experimental resources were independently secured by the listed authors. The authorship and contribution statements reflect the contributions made as of the initial public release of this work. All listed authors have reviewed and approved this version for public dissemination. Subsequent changes to authorship and contributor roles, if any, will reflect actual contributions and follow applicable institutional and publication ethics guidelines.

\FloatBarrier
\bibliographystyle{plainnat}
\bibliography{references}
\clearpage
\onecolumn
\appendix
\crefalias{section}{appendix}
\crefalias{subsection}{subappendix}
\numberwithin{equation}{section}
\small
\section{Related works}\label{app:related}

This section first reviews methods that model cell state--niche correlations, together with the limitations that CS2 addresses. It then reviews work that teaches large language models (LLMs) domain-specific biological patterns and data.

\paragraph{Cell state--niche modeling.}
NCEM~\citep{fischer2023ncem} framed niche effects as a prediction problem: it models a cell's gene expression as a function of its spatial neighborhood, using graph neural networks such as graph convolutional networks (GCNs) over the spatial graph of cells. A GCN aggregates neighbors with weights fixed by the graph structure, which is less expressive than the attention-based graph models that followed. GITIII~\citep{xiao2026gitiii} uses a graph transformer that predicts a cell's deviation from its cell-type mean from the expression of its neighbors, and interprets the learned model to infer single-cell-level interactions. Both models, however, are trained per dataset on a fixed input: the gene panel and the cell types of that dataset define the input and output dimensions. A trained model therefore cannot take a new dataset whose panel or annotation contains genes or cell types it has not seen, and every new dataset requires a new model. GITIII-scale~\citep{xiao2026gitiiiscale} pretrains a single pan-cancer model across samples and platforms on a shared gene vocabulary. Its pan-cancer training corpus pairs spatial measurements with single-cell RNA-seq from the same specimen. CS2 uses annotated spatial data alone. Genes and cell types enter as text, so one model reads any panel and any annotation, needs only a spatial dataset with cell-type labels, and applies to new datasets without retraining.

HoloNet uses ligand and receptor expression to construct a spatial communication graph for each ligand--receptor pair. It combines these graphs with cell-type information to predict downstream gene expression. The original study used three 10x Visium datasets and one Slide-seqV2 dataset with broad gene coverage~\citep{li2023holonet}. In single-cell IST, a targeted panel can omit one or both partners of many pairs. When too few complete pairs are measured, as in the MERFISH example discussed in that study, HoloNet cannot construct the required graphs. This limits its use across the heterogeneous panels studied here.

\paragraph{Transfer across panels.}
GeST~\citep{hao2025gest} uses spatial pretraining to generate expression profiles from neighboring cells. CS2 asks a gene-specific question about expression relative to a section-specific cell-type mean. Representing the query as text lets a single model score new gene names without fitting a new output layer. Our evaluation includes 741 genes unseen as targets during spatial post-training.

\paragraph{Teaching LLMs biological data.}
Cell2Sentence (C2S)~\citep{levine2024c2s} writes a single-cell transcriptome as a sequence of gene names ordered by expression, so that a pretrained LLM can read and generate cells as text. C2S-Scale~\citep{rizvi2026c2sscale} scales this approach to models of up to 27B parameters, trained on cell sentences of more than 50 million cells together with biological text. It shows that LLMs learn single-cell expression data from cell sentences and outperform previous methods on downstream single-cell RNA-seq tasks. Beyond transcriptomics, ProLLaMA~\citep{lv2024prollama} and InstructProtein~\citep{wang2024instructprotein} adapt general-purpose LLMs to protein sequences through continued pretraining and instruction tuning, which shows that LLMs also learn other structured, domain-specific biological data well. In spatial transcriptomics, LLMiniST~\citep{wei2025llminist} uses neighboring expression and cell-type composition to identify niches zero-shot. TissueNarrator~\citep{liu2025tissuenarrator} conditions on spatially annotated gene lists to generate cellular profiles. Spatial experiments with C2S-Scale~\citep{rizvi2026c2sscale} include niche prediction and neighbor generation from cell sentences. CS2 instead asks whether expression of a named gene deviates above or below the section-specific cell-type mean. Its inputs include neighboring cell sentences, types, distances and contact flags. After spatial post-training on 21 studies, we test the same model without fine-tuning on five new studies, including genes never used as prediction targets (\cref{tab:heldout,tab:zeroshot}).

\clearpage
\section{Datasets, harmonization and splits}
\label{app:data}

\subsection{Collection and harmonization}
\paragraph{Inclusion criteria.}
A dataset is included if it (1) profiles human tissue; (2) was generated on a single-cell-resolution imaging platform, namely MERFISH/MERSCOPE, 10x Xenium (v1 or Prime 5K) or NanoString/Bruker CosMx (1K or 6K panels); and (3) provides a cell-type annotation for every retained cell, released by the original study or by the data provider. Sequencing-based platforms (Visium, Visium HD, Stereo-seq, Slide-seq) and third-party re-annotations are excluded. This work uses 28 datasets with 412 sections and 11.5M cells (\cref{tab:datasets}). For very large studies only a subset of whole sections is kept, chosen section by section so that no organ group dominates the cell count.

\paragraph{Genes.}
Feature names are mapped to HGNC symbols (one pinned release), resolving in order: Ensembl identifiers; approved symbols (case-sensitive, then case-insensitive); unique previous symbols; unique aliases; withdrawn-and-merged symbols; and unique NCBI synonyms. Spreadsheet-damaged names (e.g.\ \texttt{1-Mar}) are repaired. Composite CosMx probes are expanded to the full symbol list (e.g.\ \texttt{CCL3/CCL3L1/CCL3L3}), so the same probe has the same name in every dataset. Before quality control, the 28 datasets contained a total of 11{,}754 distinct genes. Features that are not genes keep their original names, including viral probes, allele-specific probes and obsolete clone-based lncRNA names. Negative-control and blank codewords are removed.

\paragraph{Coordinates and annotations.}
All coordinates are converted to micrometers using per-run pixel sizes: 0.12028 or $0.18\,\mu$m per pixel for CosMx (detected from the field-of-view extent), $0.2125\,\mu$m per pixel for Xenium morphology-image coordinates, and $\times1000$ for releases in millimeters. Cell-type labels are kept verbatim at the finest released level. Cells with non-informative annotations (e.g.\ ``Unassigned'', ``low\_quality'') are kept as neighbors but never labeled or used as central cells.

\subsection{Dataset-level splits}
\paragraph{Validation and test.}
The unit of splitting is the dataset, and datasets from one study are kept on the same side. The validation split covers two organ groups and two technologies. The test split covers four organ groups and three technologies (\cref{tab:heldout}). Two datasets are used for validation (Crohn's fistula, Xenium 480-plex; diabetic kidney disease, CosMx) and five for testing (ovarian cancer, Xenium Prime 5K; NSCLC, CosMx; IPF lung, Xenium; J-pouch, CosMx; fibrotic liver, MERFISH). The remaining 21 datasets form the training set. \Cref{tab:datasets} lists every dataset with its split and its source publication or repository.

\paragraph{Example counts.}
Every labeled entry of a split is one direct example (\cref{tab:examples}). The training set has 6{,}991{,}491 cells with at least one labeled gene; one epoch over them gives 898.7M direct and 423.8M pair examples, which are grouped into 20.9M prompts with an estimated $8.3\times10^{10}$ tokens in total (\cref{app:efficiency}). We score all labeled entries for the direct task. Groups lacking either class are excluded when computing corrected AUROC (\cref{sec:metrics}). We also construct validation pairs for checkpoint selection.

\begin{table}[htbp]
\centering
\caption{Direct examples per split: the labeled (cell, gene) entries, by answer. A pair example compares the same gene in two cells of the same type and section (\cref{sec:tasks}) and is built from the same labels.}
\label{tab:examples}
\small
\begin{fittabular}{@{}lrrr@{}}
\toprule
Split & Direct examples & Up / down & Up share \\
\midrule
Train & 898.7M & 142.3M / 756.4M & 15.8\% \\
Validation & 140.2M & 19.0M / 121.2M & 13.6\% \\
Test & 864.4M & 108.6M / 755.8M & 12.6\% \\
\bottomrule
\end{fittabular}
\end{table}

\FloatBarrier
\subsection{Unseen content of the evaluation sets}
\Cref{tab:heldout} lists, for each validation and test dataset, what is unseen in training.

\paragraph{Genes.}
We classify a gene as unseen if it was never a prediction target during spatial post-training. Of the 5{,}772 test genes, 741 meet this definition.

\paragraph{Cell types.}
Released annotations differ between studies, so we map them to a common vocabulary of detailed types (56 in the training set). This vocabulary is used only for this analysis. The model reads the released annotations verbatim. We count a detailed cell type as unseen if it lacks its own label in the spatial post-training data. Under this definition, 16 of the 38 test cell types are unseen (\cref{tab:celltypes}). In the liver dataset, 90.4\% of cells belong to unseen types. In the ovarian and NSCLC datasets, the immune and stromal types are seen and the tumor cells are unseen. In the IPF lung and J-pouch datasets, more than 90\% of cells belong to seen types, so these mainly test transfer to a new study.

\paragraph{Matrix entries.}
To summarize both axes, we count the entries of each dataset's cell-by-gene matrix (annotated cells $\times$ panel genes) whose gene or cell type is unseen. Over the test set, 46.4\% of entries are unseen in this sense: 9.2\% have an unseen gene and 42.2\% an unseen cell type. Most of the latter are tumor cells of the ovarian and NSCLC datasets (cancer, but a different cancer type from the primary tumors in training) and the hepatocytes, liver sinusoidal endothelial cells and stellate cells of the liver dataset. Of the 5{,}565 test genes with at least one up or down label, 690 (12.4\%) are unseen.

\begin{table}[H]
\centering
\caption{Unseen content of each validation and test dataset relative to spatial post-training. Unseen genes were never prediction targets. Unseen cell types lacked a distinct label at the detailed annotation level (\cref{tab:celltypes}). Entry percentages refer to the full matrix of annotated cells by panel genes before filtering. The columns give the share with an unseen gene, an unseen cell type or either. $^\dagger$Cancer of a different type from the primary tumors in training. Totals count distinct genes and types across the split and pool entries across datasets.}
\label{tab:heldout}
\footnotesize
\setlength{\tabcolsep}{3.5pt}
\begin{fittabular}{@{}ll>{\raggedright\arraybackslash}p{3.1cm}rrrrrrr@{}}
\toprule
 & \multicolumn{2}{c}{Unseen} & \multicolumn{2}{c}{Genes} & \multicolumn{2}{c}{Cell types} & \multicolumn{3}{c}{Unseen entries (\%)} \\
\cmidrule(lr){2-3}\cmidrule(lr){4-5}\cmidrule(lr){6-7}\cmidrule(l){8-10}
Dataset & organ & disease & panel & unseen & total & unseen & gene & type & any \\
\midrule
\multicolumn{10}{@{}l}{\emph{Validation}}\\
Crohn's fistula (Xenium) & no & Crohn's, diverticular & 480 & 65 & 26 & 8 & 13.5 & 3.0 & 16.1 \\
Diabetic kidney (CosMx) & no & diabetic kidney disease & 989 & 11 & 13 & 6 & 1.1 & 46.0 & 46.6 \\
\textit{Total} & 0 of 2 & 3 & 1{,}273 & 76 & 34 & 14 & 8.0 & 22.3 & 29.8 \\
\midrule
\multicolumn{10}{@{}l}{\emph{Test}}\\
Ovarian cancer (Xenium 5K) & ovary & ovarian cancer$^\dagger$ & 5{,}101 & 622 & 9 & 3 & 12.2 & 52.6 & 58.4 \\
IPF lung (Xenium) & no & -- & 343 & 29 & 29 & 8 & 8.5 & 7.3 & 15.1 \\
J-pouch (CosMx) & no & -- & 974 & 3 & 8 & 1 & 0.3 & 1.9 & 2.2 \\
Fibrotic liver (MERFISH) & liver & fibrotic liver disease & 317 & 99 & 5 & 4 & 31.2 & 90.4 & 93.4 \\
NSCLC (CosMx) & no & NSCLC$^\dagger$ & 960 & 0 & 15 & 1 & 0.0 & 39.2 & 39.2 \\
\textit{Total} & 2 of 4 & 1 (3 incl.\ $^\dagger$) & 5{,}772 & 741 & 38 & 16 & 9.2 & 42.2 & 46.4 \\
\bottomrule
\end{fittabular}
\end{table}

\clearpage
\begin{table}[H]
\centering
\caption{Training status of every cell type in each test dataset. A detailed type is seen if it has its own label in spatial post-training and unseen otherwise. Numbers in parentheses are percentages of the dataset's annotated cells; bold text gives the number of detailed types and their total share. $^\ddagger$Labels too coarse to assign a detailed type; the broad type they name occurs in training, so their cells count as seen, but they are not counted as types. $^\S$One released label that covers two types.}
\label{tab:celltypes}
\footnotesize
\setlength{\tabcolsep}{4pt}
\begin{tabularx}{\textwidth}{@{}>{\raggedright\arraybackslash}p{1.5cm}>{\raggedright\arraybackslash}X>{\raggedright\arraybackslash}p{6.5cm}@{}}
\toprule
Test dataset & Seen & Unseen \\
\midrule
Ovarian cancer & \textbf{6 types, 47.4\%}: fibroblast (15.8), smooth muscle cell (15.2), macrophage (6.8), vascular endothelial cell (5.5), pericyte (1.2), urothelial cell (0.5); \emph{generic labels}$^\ddagger$: T/NK cell (2.5) & \textbf{3 types, 52.6\%}: ovarian carcinoma cell (51.4), fallopian tube epithelial cell (0.7), multiciliated cell (0.5) \\
\addlinespace[3pt]
IPF lung & \textbf{21 types, 92.7\%}: fibroblast (19.6), vascular endothelial cell (14.1), macrophage (10.4), smooth muscle cell/pericyte$^\S$ (7.5), alveolar type~II cell (6.6), CD4 T cell (6.2), plasma cell (5.3), CD8 T cell (3.6), B cell (3.2), airway secretory cell (2.9), mast cell (2.4), neutrophil (2.0), monocyte (1.9), alveolar macrophage (1.5), NK cell (1.4), conventional dendritic cell (1.0), regulatory T cell (1.0), lymphatic endothelial cell (0.8), myofibroblast (0.4), plasmacytoid dendritic cell (0.2); \emph{generic labels}$^\ddagger$: proliferating myeloid cell (0.5), proliferating T cell (0.1), proliferating airway cell ($<$0.1) & \textbf{8 types, 7.3\%}: multiciliated cell (3.1), airway basal cell (2.6), alveolar type~I cell (1.2), aberrant basaloid cell (0.3), basophil (0.1), mesothelial cell ($<$0.1), pulmonary neuroendocrine cell ($<$0.1), Langerhans cell ($<$0.1) \\
\addlinespace[3pt]
J-pouch & \textbf{7 types, 98.1\%}: myofibroblast (19.2), plasma cell (18.8), fibroblast (16.0), vascular endothelial cell (5.7), B cell (4.5), pericyte (2.2), mast cell (0.4); \emph{generic labels}$^\ddagger$: monocyte/macrophage/dendritic cell (9.6), T cell (8.0), myeloid cell (7.0), intestinal epithelial cell (6.8) & \textbf{1 type, 1.9\%}: enteric glia (1.9) \\
\addlinespace[3pt]
Fibrotic liver & \textbf{1 type, 9.6\%}: macrophage (9.6) & \textbf{4 types, 90.4\%}: hepatocyte (68.3), liver sinusoidal endothelial cell (11.5), hepatic stellate cell (10.3), cholangiocyte (0.3) \\
\addlinespace[3pt]
NSCLC & \textbf{14 types, 60.8\%}: fibroblast (12.1), neutrophil (8.8), macrophage (6.9), CD4 T cell (6.0), plasma cell (5.0), vascular endothelial cell (5.0), B cell (3.6), conventional dendritic cell (2.2), CD8 T cell (2.1), plasmacytoid dendritic cell (1.7), mast cell (1.5), monocyte (1.1), NK cell (1.0), regulatory T cell (0.8); \emph{generic labels}$^\ddagger$: lung epithelial cell (3.1) & \textbf{1 type, 39.2\%}: NSCLC tumor cell (39.2) \\
\bottomrule
\end{tabularx}
\end{table}

\clearpage
{\scriptsize
\setlength{\tabcolsep}{2.5pt}
\setlength{\manuscriptlongtablewidth}{\dimexpr\linewidth-14\tabcolsep\relax}
\begin{longtable}{@{}
>{\raggedright\arraybackslash}p{.195\manuscriptlongtablewidth}
>{\raggedright\arraybackslash}p{.095\manuscriptlongtablewidth}
>{\raggedleft\arraybackslash}p{.085\manuscriptlongtablewidth}
>{\raggedright\arraybackslash}p{.100\manuscriptlongtablewidth}
>{\raggedright\arraybackslash}p{.190\manuscriptlongtablewidth}
>{\raggedleft\arraybackslash}p{.045\manuscriptlongtablewidth}
>{\raggedleft\arraybackslash}p{.090\manuscriptlongtablewidth}
>{\raggedright\arraybackslash}p{.200\manuscriptlongtablewidth}@{}}
\caption{The 28 datasets used in this work. Dataset names give the accession or source and the tissue; Source cites the publication describing the data or, where none exists, the data repository. Genes: genes per section after harmonization (range if a dataset uses two panels). Sections and cells are those used.}
\label{tab:datasets}\\
\toprule
Dataset & Tech. & Genes & Organ & Disease & Sect. & Cells & Source \\
\midrule
\endfirsthead
\toprule
Dataset & Tech. & Genes & Organ & Disease & Sect. & Cells & Source \\
\midrule
\endhead
\bottomrule
\endfoot
\multicolumn{8}{@{}l}{\emph{Training}}\\
Fang2022 Cortex & MERFISH & 250--3{,}999 & brain & normal & 15 & 99{,}016 & \citealp{fang2022cortex} \\
Figshare32810471 UC cohort2 & CosMx & 1{,}000 & colon & ulcerative colitis & 26 & 126{,}368 & \citealp{wei2026uc} \\
GSE349189 Lung & Xenium & 380--480 & lung & emphysema, fibrosis, normal & 4 & 262{,}664 & \citealp{chichelnitskiy2026lung} \\
SEAAD HPF MEC & Xenium & 433 & brain & not reported & 2 & 262{,}465 & \citealp{hawrylycz2024seaad} \\
GSE345644 Bladder & Xenium & 480 & bladder & normal & 1 & 87{,}153 & \citealp{santo2026bladder} \\
SEAAD MTG & MERFISH & 140 & brain & Alzheimer's disease, normal & 29 & 628{,}280 & \citealp{hawrylycz2024seaad} \\
Zenodo23270996 RA Synovium & CosMx & 973 & synovium & rheumatoid arthritis, osteoarthritis, normal & 4 & 166{,}078 & \citealp{siso2026synovium} \\
GSE301280 Acne & Xenium & 100 & skin & acne, normal & 24 & 258{,}965 & \citealp{durgin2026acne} \\
GSE305393 BrainTumor & CosMx & 6{,}179 & brain & glioma, brain metastasis & 59 & 94{,}642 & \citealp{morad2025brain} \\
GSE328692 RCC & CosMx & 960 & kidney & renal cell carcinoma & 1 & 116{,}228 & \citealp{madrigal2026renal} \\
GSE335962 BoneMarrow & Xenium & 5{,}101 & bone marrow & clonal hematopoiesis, normal & 6 & 183{,}127 & \citealp{aguilarnavarro2026marrow} \\
GSE345643 RV Heart & Xenium & 477 & heart & right-ventricular failure, pulmonary hypertension, normal & 9 & 625{,}305 & \citealp{kuznetsov2026heart} \\
SEAAD CaH & Xenium & 464 & brain & Alzheimer's disease, normal & 17 & 629{,}419 & \citealp{hawrylycz2024seaad} \\
Zenodo8206638 AD Cortex & Xenium & 266 & brain & Alzheimer's disease & 6 & 494{,}376 & \citealp{millet2024microglia} \\
GSE280634 PDAC & Xenium & 280 & pancreas & pancreatic ductal adenocarcinoma & 8 & 694{,}624 & \citealp{han2024pdac} \\
GSE303070 CRC & CosMx & 960--1{,}000 & colon & colorectal cancer, adjacent normal & 20 & 660{,}016 & \citealp{pattison2025colorectal} \\
GSE308624 Gastric & CosMx & 1{,}000 & stomach & gastric cancer & 71 & 200{,}182 & \citealp{chen2025gastric} \\
GSE337336 MF & CosMx & 1{,}000 & skin & mycosis fungoides & 16 & 65{,}717 & \citealp{choi2026mycosis} \\
HMBA BG & MERFISH & 299 & brain & normal & 13 & 643{,}755 & \citealp{hewitt2025basal} \\
Qian2025 DevCortex & MERFISH & 300 & brain & normal (fetal and adult) & 2 & 646{,}783 & \citealp{qian2025cortex} \\
Zenodo17229782 BRCA1 Breast & Xenium & 313 & breast & breast cancer, preneoplasia (BRCA1 carrier) & 1 & 164{,}000 & \citealp{sun2025brca1} \\
\midrule
\multicolumn{8}{@{}l}{\emph{Validation}}\\
Figshare33684343 Crohn's Fistula & Xenium & 480 & intestine, perianal & Crohn's disease, diverticular disease, normal & 5 & 752{,}466 & \citealp{mcgregor2026fistula} \\
GSE325587 Kidney DKD & CosMx & 989 & kidney & diabetic kidney disease, normal & 17 & 362{,}490 & \citealp{meadows2026kidney} \\
\midrule
\multicolumn{8}{@{}l}{\emph{Test}}\\
10x Ovarian & Xenium & 5{,}101 & ovary & ovarian cancer & 1 & 406{,}611 & \citealp{10xgenomics2024ovarian} \\
Bruker NSCLC & CosMx & 960 & lung & non-small cell lung cancer & 8 & 771{,}236 & \citealp{he2022cosmx} \\
GSE250346 IPF Lung & Xenium & 343 & lung & pulmonary fibrosis, normal & 31 & 1{,}198{,}667 & \citealp{vannan2025lung} \\
GSE283625 Jpouch & CosMx & 974 & intestine (ileal pouch) & ulcerative colitis (J-pouch) & 8 & 352{,}531 & \citealp{olivas2025pouch} \\
Liver MERFISH Dryad & MERFISH & 317 & liver & fibrotic liver disease, normal & 8 & 575{,}361 & \citealp{watson2025liver} \\
\end{longtable}}

\section{Cell-state label construction}
\label{app:labels}

This appendix specifies every step of the label pipeline summarized in \cref{sec:data}. All steps run on the 28 datasets of this work (412 sections, 11.5M cells, $9.2\times10^{9}$ cell--gene entries), each dataset independently. They run in the order (a) niche model, (b) niche dependence, (c) extremes, (d) consistency, (e) spillover. Steps (d) and (e) discard provisional calls from step (c) without changing their direction.

\subsection{Normalization, cell state and neighborhoods}
For cell $i$ in section $s(i)$ with raw counts $u_{ig}$, the normalized expression is
$x_{ig}=\log\!\big(1+10^4\,u_{ig}/\sum_{g'}u_{ig'}\big)$ (total-count normalization followed by $\log(1+\cdot)$; \citealp{wolf2018scanpy}).
The cell-type average $\bar{x}_{s c g}$ is the mean of $x_{ig}$ over all cells of section $s$ annotated as type $c$, and the cell state is $\delta_{ig}=x_{ig}-\bar{x}_{s(i)c_i g}$. Averages are computed per section rather than per dataset, which removes section-level batch offsets. Cells with non-informative annotations (e.g.\ ``Unassigned'' or ``low\_quality'') are used as neighbors and enter the averages, but receive no labels. The same holds for spatially isolated cells, whose nearest neighbor is farther than $80\,\mu$m.

\subsection{Step (a): niche model}
We train one GITIII model~\citep{xiao2026gitiii} per (dataset, gene panel) combination, pooling all sections that share the panel (31 models; three datasets use two panels). Below, ``model'' refers to one such combination. GITIII is a graph transformer that predicts a cell's state vector $\boldsymbol{\delta}_i\in\mathbb{R}^{G}$ from its 50 nearest neighbors in the same section (the cell itself included). Its inputs are chosen so that the model can only use niche information:
\begin{itemize}[leftmargin=1.5em,itemsep=1pt,topsep=2pt]
  \item \textbf{Node features.} A neighbor of a different type contributes its normalized expression $\mathbf{x}_j$. A neighbor of the same type as $i$, and $i$ itself, contributes only the type average $\bar{\mathbf{x}}_{s c_i}$. The target cell's own expression is therefore never an input. A learned cell-type embedding is added to every node, plus a section embedding when a model pools several sections.
  \item \textbf{Edge features.} Position enters only through five radial functions of the center--neighbor distance $d$: $1/(d{+}1)$, $1/(\sqrt{d}{+}1)$, $1/(1{+}d^2)$, $e^{-d}$ and $e^{-d^2}$. These are combined with ligand-activity scores of the neighbor, computed for the ligands of the NicheNet~v2 database~\citep{browaeys2020nichenet} that are measured on the panel (24--790 per model).
  \item \textbf{Architecture.} One edge-conditioned attention layer (node dimension 256, edge dimension 48, attention dimension 8) aggregates the neighbors into a prediction $\hat{\boldsymbol{\delta}}_i\in\mathbb{R}^{G}$ for all genes.
\end{itemize}
The model is trained with the mean-squared error $\|\hat{\boldsymbol{\delta}}_i-\boldsymbol{\delta}_i\|_2^2$ and AdamW (learning rate $10^{-4}$, $\beta=(0.99,0.999)$, batch 256). For each dataset and panel, we randomly split eligible cells into 80\% for training and 20\% for validation. We use early stopping (at most 50 epochs, patience of at least 5 epochs, at least 3{,}000 steps for small panels). We select the GITIII checkpoint with the lowest validation MSE and predict expression deviations for all eligible cells in both splits. Steps (b)--(e) convert these predictions into filtered labels. Relative to the original GITIII we pool the sections of a panel, with per-section type averages and a section embedding. Training all 31 models took 6.6 GPU-hours (best epoch 2--18, median 7), and 98.5\% of cells received a prediction. The niche model is weak in absolute terms: on held-out cells it explains about 1--6\% of cell-state variance for pooled models, and the sign of the raw prediction agrees with the observed sign for only 47--56\% of entries. Steps (b)--(e) therefore select entries statistically instead of trusting raw predictions.

\subsection{Steps (b)--(e): from predictions to labels}
Let $P_{c}$ denote all predicted cells of type $c$ in a model and $V_{c}\subseteq P_{c}$ its validation cells.
\begin{description}[leftmargin=1.2em,itemsep=2pt,topsep=2pt,font=\normalfont\itshape]
  \item[(b) Niche dependence.] For each (type, gene) pair, compute the Pearson correlation $r_{cg}$ between $\hat{\delta}_{ig}$ and $\delta_{ig}$ over \emph{all} held-out cells $i\in V_c$, with $n=|V_c|$. The statistic $t=r_{cg}\sqrt{n-2}/\sqrt{1-r_{cg}^2}$ gives a one-sided $p$-value $P(T_{n-2}>t)$. We apply the Benjamini--Hochberg procedure over all (type, gene) pairs of the model and keep pairs with $q<0.05$; the decision applies to every cell of the pair. The test screens for positive associations even when they are small. In fact, the median $r$ of kept pairs is at most 0.18 in every model. Held-out cells share sections with training cells, so cells are not strictly independent and the nominal false-discovery rate is approximate; the shuffled-prediction control below gives an empirical check. Correlating on all held-out cells, not only on cells whose predicted and observed signs agree, matters: a sign-filtered correlation is inflated by selection and reaches $r\approx0.6$--$0.75$ even for shuffled predictions. Pairs whose predictions are nearly constant over $P_c$ (coefficient of variation $\mathrm{std}(|\hat{\delta}|)/\mathrm{mean}(|\hat{\delta}|)<0.05$) are also removed; this guard removed no entries.
  \item[(c) Extreme predictions.] With $n=|P_c|$ and $m=\mathrm{round}(0.3\,n)$, the $m$ cells with the largest $\hat{\delta}_{ig}$ are labeled \emph{up} if $\hat{\delta}_{ig}>0$, and the $m$ smallest are labeled \emph{down} if $\hat{\delta}_{ig}<0$. All other cells of the pair are \emph{neutral}. Ties at a cut point are broken uniformly at random so that each set has exactly $m$ cells. Using ranks rather than a threshold on $\hat{\delta}$ makes the rule insensitive to the scale of the predictions, which differs between models.
  \item[(d) Agreement with observation.] An up call with $\delta_{ig}<0$, or a down call with $\delta_{ig}\ge0$, is discarded. Because counts are sparse, most cells lie below their type mean, so this step removes mostly up calls. Under this convention an up call with $\delta_{ig}=0$ is kept; this matters only where a gene is undetected in a whole (section, type) group, which is frequent in one dataset (Fang2022) and rare elsewhere.
  \item[(e) Spillover.] Let $J_i$ be the cells of a type other than $c_i$ among the three nearest neighbors of $i$ (so $0\le|J_i|\le3$). An up call is discarded as spillover-suspect if $\sum_{j\in J_i}u_{jg}>2.4\,u_{ig}$ on raw counts. The fold comes from the idealized diffusion model of \cref{app:spill}: a cell in direct contact with a source cell of equal size receives $5/12$ of the source's signal. By superposition, the expected spillover into cell $i$ is $\tfrac{5}{12}\sum_{j\in J_i}u_{jg}$, and a central count $u_{ig}<\tfrac{5}{12}\sum_{j\in J_i}u_{jg}$, i.e.\ $\sum_{j\in J_i}u_{jg}>\tfrac{12}{5}u_{ig}$, could be explained by spillover alone. Treating every neighbor as touching maximizes the predicted spillover, so the rule errs toward discarding up calls and favors label precision over recall; it is a heuristic, since real cells differ in size and shape. Only up calls are tested, because transcripts misassigned from a neighbor add counts to the central cell and can create a spurious increase but not a spurious decrease. Raw counts are used because spillover acts on molecules, before normalization.
\end{description}
The remaining \emph{up} and \emph{down} entries are the supervision targets. \emph{Neutral} entries are used only as comparison partners in the pair task (\cref{sec:tasks}).

\subsection{Label statistics and null control}
\Cref{tab:label-stats} gives the fate of every cell--gene entry. Step (b) removes a third of the matrix. Before step (d), up and down calls are balanced (19.2\% of entries each); step (d) removes 45.0\% of all calls, mostly up calls. The resulting labels are dominated by down calls (up:down $\approx$ 1:6.0), which motivates the class weights in \cref{eq:weights}. Step (e) removes about 13\% of the remaining up calls; with a fold of 3 instead of 2.4 the up share would be 3.06\% instead of 2.93\%, so the result is insensitive to the exact constant. To check that step (b) separates niche signal from noise, we reran the entire pipeline after permuting predictions within each (section, cell type) group. Only 0.042\% of entries then received an up or down label, compared with 20.6\% for the real predictions (0.2\% of the real amount). The shuffled share stays at or below 0.13\% of the matrix in 26 of 28 datasets. It is non-negligible relative to the real labels only for two datasets with large panels, where many more pairs are tested: Fang2022 cortex (about 30\%, up to 3{,}999 genes) and bone marrow (about 6\%, 5{,}101 genes). Per-dataset label compositions are listed in \cref{tab:label-per-dataset}.

\begin{table}[H]
\centering
\caption{Fate of all $9.2\times10^{9}$ cell--gene entries of the 28 datasets (spillover fold 2.4).}
\label{tab:label-stats}
\small
\begin{fittabular}{lrl}
\toprule
Category & \% of entries & Used in training \\
\midrule
Not predicted (non-informative label 1.56, isolated 0.06) & 1.62 & -- \\
Removed at step (b), no reproducible niche dependence & 34.26 & -- \\
Neutral (step c) & 25.76 & pair partner only \\
Removed at step (d), sign disagrees with observation & 17.27 & -- \\
Spillover-suspect up (step e) & 0.46 & -- \\
\textbf{Up} & \textbf{2.93} & direct + pair \\
\textbf{Down} & \textbf{17.71} & direct + pair \\
\midrule
Shuffled-prediction null: up + down & 0.042 & -- \\
\bottomrule
\end{fittabular}
\end{table}

{\scriptsize
\setlength{\tabcolsep}{4pt}
\setlength{\manuscriptlongtablewidth}{\dimexpr\linewidth-16\tabcolsep\relax}
\begin{longtable}{@{}
>{\raggedright\arraybackslash}p{.28\manuscriptlongtablewidth}
>{\raggedleft\arraybackslash}p{.14\manuscriptlongtablewidth}
>{\raggedleft\arraybackslash}p{.12\manuscriptlongtablewidth}
>{\raggedleft\arraybackslash}p{.06\manuscriptlongtablewidth}
>{\raggedleft\arraybackslash}p{.07\manuscriptlongtablewidth}
>{\raggedleft\arraybackslash}p{.08\manuscriptlongtablewidth}
>{\raggedleft\arraybackslash}p{.11\manuscriptlongtablewidth}
>{\raggedleft\arraybackslash}p{.07\manuscriptlongtablewidth}
>{\raggedleft\arraybackslash}p{.07\manuscriptlongtablewidth}@{}}
\caption{Label composition per dataset (spillover fold 2.4), as a percentage of each dataset's cell--gene entries. Dataset names as in \cref{tab:datasets}. Genes: panel size (two values for datasets with two panels). Removed (b): pairs without reproducible niche dependence. The remainder of each row consists of entries discarded by the contradiction rule.}
\label{tab:label-per-dataset}\\
\toprule
Dataset & Cells & Genes & Up & Down & Neutral & Removed (b) & Not pred. & Spill.-up \\
\midrule
\endfirsthead
\toprule
Dataset & Cells & Genes & Up & Down & Neutral & Removed (b) & Not pred. & Spill.-up \\
\midrule
\endhead
\bottomrule
\endfoot
10x Ovarian & 406{,}611 & 5{,}101 & 1.5 & 16.7 & 23.5 & 41.5 & 0.5 & 0.1 \\
Bruker NSCLC & 771{,}236 & 960 & 5.3 & 26.9 & 39.0 & 2.6 & 0.0 & 0.4 \\
Fang2022 Cortex & 99{,}016 & 250\,/\,3{,}999 & 0.3 & 0.6 & 1.1 & 96.5 & 0.8 & 0.1 \\
Figshare32810471 UC cohort2 & 126{,}368 & 1{,}000 & 2.1 & 9.8 & 14.7 & 43.5 & 19.7 & 0.2 \\
Figshare33684343 Crohn's Fistula & 752{,}466 & 480 & 2.6 & 16.1 & 23.6 & 41.2 & 0.0 & 0.7 \\
GSE250346 IPF Lung & 1{,}198{,}667 & 343 & 3.4 & 20.7 & 30.7 & 23.5 & 0.0 & 0.8 \\
GSE280634 PDAC & 694{,}624 & 280 & 5.6 & 25.4 & 37.6 & 5.4 & 0.7 & 1.0 \\
GSE283625 Jpouch & 352{,}531 & 974 & 3.3 & 22.5 & 32.4 & 19.3 & 0.0 & 0.3 \\
GSE301280 Acne & 258{,}965 & 100 & 6.8 & 21.4 & 33.1 & 17.2 & 0.2 & 0.9 \\
GSE303070 CRC & 660{,}016 & 960\,/\,1{,}000 & 4.9 & 25.5 & 36.8 & 8.1 & 0.0 & 0.8 \\
GSE305393 BrainTumor & 94{,}642 & 6{,}179 & 1.5 & 12.8 & 17.9 & 55.3 & 0.0 & 0.0 \\
GSE308624 Gastric & 200{,}182 & 1{,}000 & 2.3 & 15.4 & 22.4 & 44.1 & 0.0 & 0.1 \\
GSE325587 Kidney DKD & 362{,}490 & 989 & 2.7 & 17.6 & 25.2 & 19.8 & 17.4 & 0.2 \\
GSE328692 RCC & 116{,}228 & 960 & 3.7 & 16.7 & 24.7 & 24.1 & 14.2 & 0.3 \\
GSE335962 BoneMarrow & 183{,}127 & 5{,}101 & 0.4 & 4.7 & 6.7 & 83.1 & 0.3 & 0.0 \\
GSE337336 MF & 65{,}717 & 1{,}000 & 3.7 & 14.5 & 22.0 & 44.9 & 0.0 & 0.4 \\
GSE345643 RV Heart & 625{,}305 & 477 & 2.9 & 19.3 & 28.0 & 30.3 & 0.0 & 0.6 \\
GSE345644 Bladder & 87{,}153 & 480 & 0.4 & 1.1 & 1.8 & 26.5 & 69.2 & 0.0 \\
GSE349189 Lung & 262{,}664 & 380\,/\,480 & 4.2 & 18.9 & 28.3 & 29.4 & 0.0 & 1.0 \\
HMBA BG & 643{,}755 & 299 & 4.2 & 23.1 & 33.9 & 15.5 & 0.0 & 0.9 \\
Liver MERFISH Dryad & 575{,}361 & 317 & 6.7 & 26.4 & 39.8 & 0.4 & 0.0 & 0.5 \\
Qian2025 DevCortex & 646{,}783 & 300 & 6.4 & 19.1 & 31.9 & 20.4 & 0.0 & 2.1 \\
SEAAD CaH & 629{,}419 & 464 & 5.6 & 23.1 & 35.8 & 10.8 & 0.0 & 2.2 \\
SEAAD HPF MEC & 262{,}465 & 433 & 3.6 & 20.4 & 30.1 & 25.5 & 0.0 & 1.0 \\
SEAAD MTG & 628{,}280 & 140 & 6.5 & 20.2 & 35.3 & 11.7 & 0.2 & 3.7 \\
Zenodo17229782 BRCA1 Breast & 164{,}000 & 313 & 7.1 & 23.0 & 35.3 & 11.9 & 0.0 & 1.3 \\
Zenodo23270996 RA Synovium & 166{,}078 & 973 & 3.6 & 22.3 & 31.4 & 21.5 & 0.0 & 0.5 \\
Zenodo8206638 AD Cortex & 494{,}376 & 266 & 1.2 & 22.1 & 30.4 & 24.2 & 0.1 & 0.1 \\
\midrule
\textit{All 28 datasets} & 11{,}528{,}525 & -- & 2.9 & 17.7 & 25.8 & 34.3 & 1.6 & 0.5 \\
\end{longtable}}

\section{Derivation of the spillover threshold}
\label{app:spill}

This appendix derives the fold $2.4$ used by the spillover step~(e) of the label pipeline (\cref{sec:data,app:labels}).

\subsection{Introduction and problem formulation}

Spatial transcriptomics aims to measure gene expression while preserving the spatial organization of tissue. In single-cell-resolution assays, the assignment of detected transcripts to individual cells is affected by several sources of uncertainty. These can include imperfect cell segmentation, optical or spatial localization errors, overlap of cells across the imaging axis, and transcripts that spread beyond the cell in which they originated. Recent work has documented transcript spillover and signal mixing between neighboring cellular regions in spatial transcriptomics data, including Xenium-based measurements \citep{bilous2026xenium}.

A useful first step toward understanding the geometric component of this problem is to construct a simple spatial model. In such a model, a source cell generates a molecular concentration field, and a neighboring target cell accumulates part of that field. The amount of signal in the target region depends on the distance-decay law of the molecular contribution, the sizes and shapes of the cells, and their relative positions.

Here, we study an idealized three-dimensional setting in which every infinitesimal volume element of a source cell contributes to the concentration field according to an inverse-distance kernel. We compare the integrated concentration in the source region with that in an identical, directly contacting target region. The purpose is to establish a transparent analytical baseline that can later be generalized to finite-time diffusion, molecular degradation, heterogeneous source distributions, realistic cell geometries, and experimentally estimated transport parameters.

\subsection{Theoretical basis for the inverse-distance kernel}
\label{sp:sec:kernel}

\paragraph{Steady-state diffusion from a point source.}

Consider a point source at the origin that releases molecules continuously at rate $q$ (molecules per unit time) into an unbounded, homogeneous, isotropic three-dimensional medium. Let $c(\mathbf{x},t)$ denote the molecular concentration and let $D$ be the diffusion coefficient. Away from the source, concentration evolves according to Fick's diffusion equation,
\begin{equation}
  \frac{\partial c}{\partial t}=D\nabla^2 c.
\end{equation}

At steady state, the point source is represented by a Dirac delta distribution, giving
\begin{equation}
  D\nabla^2 c(\mathbf{x})+q\,\delta(\mathbf{x})=0.
  \label{sp:eq:steady_point_source}
\end{equation}
For $r=|\mathbf{x}|>0$, the source term vanishes and spherical symmetry implies that $c$ depends only on $r$. The radial Laplacian is
\begin{equation}
  \nabla^2 c(r)
  =\frac{1}{r^2}\frac{\dd}{\dd r}
    \left(r^2\frac{\dd c}{\dd r}\right).
\end{equation}
Thus, for $r>0$,
\begin{equation}
  \frac{\dd}{\dd r}
  \left(r^2\frac{\dd c}{\dd r}\right)=0.
\end{equation}
Integrating twice gives
\begin{equation}
  c(r)=A+\frac{B}{r}.
\end{equation}
The condition $c(r)\to 0$ as $r\to\infty$ sets $A=0$. The constant $B$ is determined by conservation of molecular flux. The outward diffusive flux density is $-D\,\dd c/\dd r$, so the total flux through any sphere centered on the source must equal the release rate $q$:
\begin{equation}
  q=-4\pi r^2D\frac{\dd c}{\dd r}.
\end{equation}
Substituting $c(r)=B/r$ yields $q=4\pi DB$, and therefore
\begin{equation}
  \boxed{
    c(r)=\frac{q}{4\pi D}\frac{1}{r}.
  }
  \label{sp:eq:point_source_kernel}
\end{equation}
Consequently, the steady-state Green's function for diffusion in this idealized three-dimensional setting is
\begin{equation}
  \boxed{
    \Green(r)=\frac{1}{4\pi D r},
    \qquad \Green(r)\propto\frac{1}{r}.
  }
  \label{sp:eq:green_function}
\end{equation}
This is the fundamental solution of the three-dimensional Poisson equation. The same inverse-distance dependence appears in classical treatments of diffusion and molecular transport \citep{crank1975diffusion,berg1977chemoreception}.

\paragraph{From a point source to a spatially distributed source.}

The diffusion equation is linear, so contributions from multiple sources superpose. Suppose a source region $\Ssrc$ contains a uniform molecular release-rate density $\rho_0$ (molecules per unit volume per unit time). The steady-state concentration generated by this extended source is
\begin{equation}
  c(\mathbf{x})
  =\rho_0\int_{\Ssrc}
    \Green(|\mathbf{x}-\mathbf{y}|)\,\dd V_{\mathbf{y}}
  =\frac{\rho_0}{4\pi D}
    \int_{\Ssrc}\frac{1}{|\mathbf{x}-\mathbf{y}|}
    \,\dd V_{\mathbf{y}}.
  \label{sp:eq:distributed_source}
\end{equation}
Here, $\mathbf{y}$ is the location of an infinitesimal source element and $\mathbf{x}$ is the observation location. Equation~\eqref{sp:eq:distributed_source} is the mathematical basis for the volume-source model used below.

\paragraph{When the inverse-distance kernel applies.}

The $1/r$ kernel is not a universal law for all transcript spillover. It follows under a specific set of physical assumptions:
\begin{enumerate}[label=(\roman*),leftmargin=2em]
  \item diffusion occurs in three spatial dimensions;
  \item the medium is homogeneous and isotropic, with constant diffusion coefficient $D$;
  \item the source emits continuously and the concentration field has reached steady state;
  \item molecular degradation, binding, uptake, and other first-order loss processes are negligible;
  \item the medium can be approximated as unbounded, so that distant boundaries do not dominate the field.
\end{enumerate}

These assumptions are useful for deriving a simple baseline, but may not fully describe a tissue-processing experiment. For example, if molecules undergo first-order degradation at rate $k$, the steady-state point-source kernel becomes the screened diffusion kernel
\begin{equation}
  \Green_k(r)
  =\frac{1}{4\pi D r}\exp\left(-\frac{r}{\lambda}\right),
  \qquad
  \lambda=\sqrt{\frac{D}{k}},
  \label{sp:eq:screened_kernel}
\end{equation}
where $\lambda$ is the characteristic diffusion length. For an instantaneous point release observed at finite time $t$, the free-space diffusion Green's function instead has Gaussian spatial dependence,
\begin{equation}
  \Green_{\mathrm{time}}(r,t)
  =\frac{1}{(4\pi Dt)^{3/2}}
    \exp\left(-\frac{r^2}{4Dt}\right).
  \label{sp:eq:transient_kernel}
\end{equation}

Moreover, transcript misassignment in spatial assays need not arise solely from extracellular molecular diffusion. Segmentation errors, optical localization, and overlap across imaging planes can also contribute to apparent signal mixing \citep{bilous2026xenium}. Accordingly, we use $1/r$ as a physically motivated idealized kernel and a tractable starting point, not as an experimentally established universal law for all transcripts or platforms.

\subsection{Model assumptions}
\label{sp:sec:assumptions}

The analytical calculation is based on the following explicit assumptions. They define the idealized system to which the final ratio applies.

\begin{enumerate}[label=\textbf{A\arabic*.},leftmargin=3.2em,itemsep=0.65em]
  \item \textbf{Three-dimensional transport.}
  The tissue environment is treated as a three-dimensional continuum. The concentration field can spread in all three spatial directions. The inverse-distance Green's function derived in \cref{sp:sec:kernel} is specific to three-dimensional steady-state diffusion; a strictly two-dimensional transport model has a different Green's function.

  \item \textbf{Perfect spherical geometry.}
  Each cell region is idealized as a mathematically perfect ball with a smooth spherical boundary. Real cells may be elongated, lobulated, flattened, or otherwise irregular. No membrane thickness, cell deformation, or flattening at the contact interface is represented.

  \item \textbf{Identical cell size.}
  The source and target spheres have the same radius $R$ and therefore the same volume, $4\pi R^3/3$. The derivation can be generalized to unequal radii, but the closed-form ratio derived here is for equal radii.

  \item \textbf{Direct contact without overlap.}
  The two spherical regions are externally tangent. Their center-to-center distance is $d=2R$, and their interiors do not overlap. The point of tangency has zero volume and does not affect the volume integrals. We also derive the more general result for non-overlapping spheres with $d\geq 2R$.

  \item \textbf{Uniform source distribution.}
  The source cell contains a spatially uniform, continuous release-rate density $\rho_0$. Every infinitesimal source volume contributes equally before accounting for distance. The target cell has zero source density. In particular, this model does not assume gene-specific or subcellular variation in transcript production.

  \item \textbf{Continuous release and steady state.}
  Sources release molecules continuously for long enough that the concentration field has reached steady state. The model is not an instantaneous-release or finite-time diffusion model.

  \item \textbf{Homogeneous and isotropic medium.}
  The diffusion coefficient $D$ is constant in space and independent of direction. The same transport law is assumed throughout the source region, the target region, and the intervening extracellular space. Interfaces between intracellular and extracellular compartments do not change the diffusion coefficient in this baseline model.

  \item \textbf{No molecular degradation or other loss.}
  Molecular degradation, enzymatic breakdown, irreversible binding, uptake, adsorption, and other first-order or localized sinks are neglected. This is the condition that permits the unscreened $1/r$ steady-state kernel. A nonzero degradation rate would instead introduce an exponential screening factor, as shown in \cref{sp:eq:screened_kernel}.

  \item \textbf{Unbounded-medium boundary condition.}
  The medium is treated as unbounded, with concentration tending to zero at infinite distance from an isolated point source. Tissue boundaries, neighboring sources, finite tissue dimensions, and external boundary conditions are not included.

  \item \textbf{Linear superposition.}
  Contributions from distinct infinitesimal source elements add linearly. This follows from the linear diffusion equation with constant $D$ and no concentration-dependent reaction terms. It allows the extended source cell to be represented as a volume integral of point-source Green's functions.

  \item \textbf{Cells are integration regions, not transport barriers.}
  The source and target spheres define spatial regions over which concentration is integrated. Their boundaries are not treated as impermeable membranes, nor is a membrane-crossing event explicitly modeled. Thus, the target sphere is a neighboring observation region, not a sink that captures every molecule entering it.

  \item \textbf{Integrated concentration is the quantity of interest.}
  For a region $A$, the model compares $Q_A=\int_A c(\mathbf{x})\,\dd V_{\mathbf{x}}$. If $c$ is interpreted as a molecular number density, this integral is the instantaneous number of molecules present in the region in the steady-state continuum model. It is not, by itself, the cumulative number of molecules that have crossed a cell boundary or the number of transcripts ultimately assigned to that cell by an assay.
\end{enumerate}

The point-source kernel diverges at $r=0$, but this singularity is integrable in three dimensions. In a spherical neighborhood of the source, the volume element is proportional to $r^2\dd r$, so the local contribution behaves as $(1/r)r^2\dd r=r\dd r$, which has a finite integral at the origin. Therefore, the self-contribution in the source-volume integral is finite.

Under these assumptions, the model isolates the geometric effect of cell size and cell-to-cell distance. The assumptions should be read as the definition of the analytical baseline, rather than as claims that every spatial transcriptomics experiment satisfies them.

\subsection{Geometric model}
\label{sp:sec:model}

Consider two identical, non-overlapping spheres in $\Rthree$, each with radius $R$:
\begin{itemize}[leftmargin=2em]
  \item $\Ssrc$ is the source sphere, containing a uniform source release-rate density $\rho_0$;
  \item $\Ttgt$ is the target sphere, which contains no sources but receives the concentration field generated by $\Ssrc$.
\end{itemize}

Let the center of the source sphere be the origin and let the center of the target sphere be $d\eone$. Thus,
\begin{equation}
  \Ssrc=\{\mathbf{y}\in\Rthree:|\mathbf{y}|\leq R\},
  \qquad
  \Ttgt=\{\mathbf{x}\in\Rthree:
       |\mathbf{x}-d\eone|\leq R\}.
\end{equation}
The spheres do not overlap when $d\geq 2R$, and they are in direct contact when
\begin{equation}
  d=2R.
  \label{sp:eq:touching}
\end{equation}

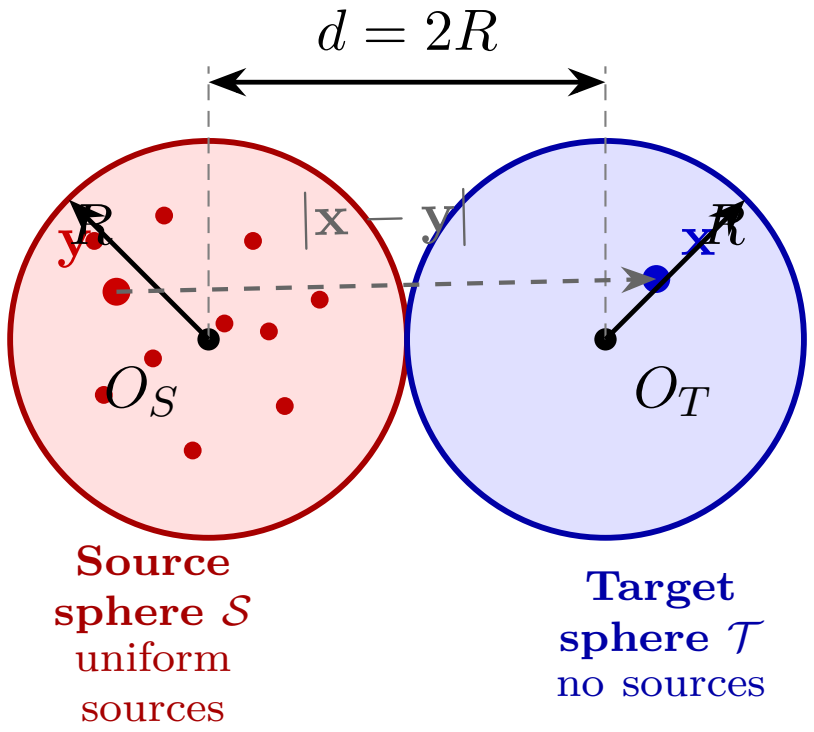
\begin{figure}[htbp]
  \centering
  \begin{tikzpicture}[scale=1.05,>=Stealth]
    \def\rad{1.25}
    \coordinate (OS) at (0,0);
    \coordinate (OT) at (2.5,0);
    \coordinate (ysrc) at (-0.58,0.30);
    \coordinate (xobs) at (2.82,0.38);

    \draw[draw=red!65!black,fill=red!12,line width=1.1pt]
      (OS) circle (\rad);
    \draw[draw=blue!65!black,fill=blue!12,line width=1.1pt]
      (OT) circle (\rad);

    \foreach \xx/\yy in {
      -0.72/0.62,-0.28/0.78,0.28/0.62,0.70/0.25,
      0.48/-0.42,-0.10/-0.70,-0.66/-0.35,0.10/0.10,
      0.38/0.05,-0.35/-0.12
    }{
      \fill[red!75!black] (\xx,\yy) circle (1.6pt);
    }

    \fill[black] (OS) circle (2pt) node[below left=2pt] {$O_S$};
    \fill[black] (OT) circle (2pt) node[below right=2pt] {$O_T$};
    \fill[red!80!black] (ysrc) circle (2.5pt)
      node[above left=1pt] {$\mathbf{y}$};
    \fill[blue!80!black] (xobs) circle (2.5pt)
      node[above right=1pt] {$\mathbf{x}$};

    \draw[densely dashed,gray] (OS) -- (0,1.72);
    \draw[densely dashed,gray] (OT) -- (2.5,1.72);
    \draw[<->,line width=0.9pt] (0,1.62) -- (2.5,1.62)
      node[midway,above=2pt] {$d=2R$};

    \draw[->,line width=0.9pt] (OS) -- (-0.88,0.88)
      node[midway,above left=1pt] {$R$};
    \draw[->,line width=0.9pt] (OT) -- (3.38,0.88)
      node[midway,above right=1pt] {$R$};

    \draw[->,dashed,thick,gray!80!black] (ysrc) -- (xobs)
      node[midway,above=3pt,sloped] {$|\mathbf{x}-\mathbf{y}|$};

    \node[align=center,text width=2.0cm,font=\scriptsize\bfseries,text=red!65!black] at (-0.35,-1.85)
      {Source sphere $\Ssrc$\\[-1pt]\normalfont\scriptsize uniform sources};
    \node[align=center,text width=2.0cm,font=\scriptsize\bfseries,text=blue!65!black] at (2.85,-1.85)
      {Target sphere $\Ttgt$\\[-1pt]\normalfont\scriptsize no sources};
  \end{tikzpicture}
  \caption{Schematic of two identical spherical regions in direct contact. The source sphere contains a uniform distribution of infinitesimal sources, whereas the target sphere contains no sources. Each source element at $\mathbf{y}$ contributes to the concentration at an observation point $\mathbf{x}$ through the inverse-distance kernel.}
  \label{sp:fig:two_spheres}
\end{figure}

For compactness, define the geometric potential
\begin{equation}
  \Phi(\mathbf{x})
  =\int_{\Ssrc}\frac{1}{|\mathbf{x}-\mathbf{y}|}
    \,\dd V_{\mathbf{y}}.
  \label{sp:eq:potential_definition}
\end{equation}
The concentration field is then
\begin{equation}
  c(\mathbf{x})=\frac{\rho_0}{4\pi D}\Phi(\mathbf{x}).
  \label{sp:eq:concentration_phi}
\end{equation}
For any region $A$, define its integrated steady-state concentration (equivalently, the expected number of molecules present in that region under this continuum steady-state model) by
\begin{equation}
  Q_A=\int_A c(\mathbf{x})\,\dd V_{\mathbf{x}}.
  \label{sp:eq:integrated_signal}
\end{equation}
Our objective is to calculate $\Qsrc/\Qtgt$ and its reciprocal.

\subsection{Integrated concentration in the source sphere}
\label{sp:sec:source_integral}

By spherical symmetry, $\Phi(\mathbf{x})$ depends only on $r=|\mathbf{x}|$. To evaluate it, use spherical coordinates for the source variable $\mathbf{y}$, with $s=|\mathbf{y}|$. The angular identity
\begin{equation}
  \int_{\mathbb{S}^2}
    \frac{1}{|\mathbf{x}-s\boldsymbol{\omega}|}
    \,\dd\Omega
  =\frac{4\pi}{\max(r,s)}
  \label{sp:eq:angular_identity}
\end{equation}
follows by aligning the polar axis with $\mathbf{x}$ and integrating over the polar angle. Therefore, for $0\leq r\leq R$,
\begin{align}
  \Phi(r)
  &=4\pi\left[
      \frac{1}{r}\int_0^r s^2\,\dd s
      +\int_r^R s\,\dd s
    \right] \\
  &=4\pi\left[
      \frac{r^2}{3}+\frac{R^2-r^2}{2}
    \right] \\
  &=2\pi\left(R^2-\frac{r^2}{3}\right).
  \label{sp:eq:inside_potential}
\end{align}

The integrated concentration in the source sphere is
\begin{align}
  \Qsrc
  &=\int_{\Ssrc}c(\mathbf{x})\,\dd V_{\mathbf{x}} \\
  &=\frac{\rho_0}{4\pi D}
    4\pi\int_0^R \Phi(r)r^2\,\dd r \\
  &=\frac{\rho_0}{4\pi D}
    8\pi^2\int_0^R
      \left(R^2-\frac{r^2}{3}\right)r^2\,\dd r \\
  &=\frac{\rho_0}{4\pi D}
    8\pi^2\left[
      \frac{R^2r^3}{3}-\frac{r^5}{15}
    \right]_0^R \\
  &=\frac{\rho_0}{4\pi D}
    \frac{32\pi^2}{15}R^5.
  \label{sp:eq:Q_source}
\end{align}
Thus,
\begin{equation}
  \boxed{
    \Qsrc=\frac{8\pi\rho_0}{15D}R^5.
  }
\end{equation}

\subsection{Integrated concentration in the target sphere}
\label{sp:sec:target_integral}

For an observation point outside the source sphere, $r=|\mathbf{x}|\geq R$, the same angular integration gives
\begin{equation}
  \Phi(r)
  =\frac{4\pi}{r}\int_0^R s^2\,\dd s
  =\frac{4\pi R^3}{3r}.
  \label{sp:eq:outside_potential}
\end{equation}
This is the inverse-distance potential of a uniform sphere: outside the sphere, it is equivalent to the potential of a point source at its center with total strength equal to the sphere's volume.

Every point in the target sphere satisfies
\begin{equation}
  |\mathbf{x}|\geq d-R\geq R,
\end{equation}
so the exterior expression in \eqref{sp:eq:outside_potential} applies throughout $\Ttgt$ (including the touching boundary when $d=2R$). Hence,
\begin{align}
  \Qtgt
  &=\int_{\Ttgt}c(\mathbf{x})\,\dd V_{\mathbf{x}} \\
  &=\frac{\rho_0}{4\pi D}
    \frac{4\pi R^3}{3}
    \int_{\Ttgt}\frac{1}{|\mathbf{x}|}\,\dd V_{\mathbf{x}}.
  \label{sp:eq:target_before_mean}
\end{align}

The function $h(\mathbf{x})=1/|\mathbf{x}|$ is harmonic on and inside the target sphere because the origin (the source center) lies outside that sphere. By the mean-value property for harmonic functions, the average of $h$ over a ball equals its value at the ball's center. Since the target center is $d\eone$ and the target volume is $V_T=4\pi R^3/3$,
\begin{equation}
  \int_{\Ttgt}\frac{1}{|\mathbf{x}|}\,\dd V_{\mathbf{x}}
  =V_T\frac{1}{d}
  =\frac{4\pi R^3}{3d}.
  \label{sp:eq:mean_value}
\end{equation}
Substituting into \eqref{sp:eq:target_before_mean},
\begin{align}
  \Qtgt
  &=\frac{\rho_0}{4\pi D}
    \left(\frac{4\pi R^3}{3}\right)
    \left(\frac{4\pi R^3}{3d}\right) \\
  &=\frac{\rho_0}{4\pi D}
    \frac{16\pi^2R^6}{9d}.
  \label{sp:eq:Q_target}
\end{align}
Therefore,
\begin{equation}
  \boxed{
    \Qtgt=\frac{4\pi\rho_0}{9D}\frac{R^6}{d}.
  }
\end{equation}

\subsection{Source-to-target ratio}
\label{sp:sec:ratio}

Taking the ratio of \eqref{sp:eq:Q_source} and \eqref{sp:eq:Q_target}, all common physical constants cancel:
\begin{align}
  \frac{\Qsrc}{\Qtgt}
  &=\frac{
      \dfrac{\rho_0}{4\pi D}\dfrac{32\pi^2}{15}R^5
    }{
      \dfrac{\rho_0}{4\pi D}\dfrac{16\pi^2}{9d}R^6
    } \\
  &=\frac{6d}{5R}.
  \label{sp:eq:general_ratio}
\end{align}
Thus, for any two non-overlapping identical spheres with $d\geq 2R$,
\begin{equation}
  \boxed{
    \frac{\Qsrc}{\Qtgt}=\frac{6d}{5R},
    \qquad
    \frac{\Qtgt}{\Qsrc}=\frac{5R}{6d}.
  }
  \label{sp:eq:both_ratios}
\end{equation}
For directly contacting spheres, $d=2R$, so
\begin{equation}
  \boxed{
    \frac{\Qsrc}{\Qtgt}=\frac{12}{5}=2.4,
    \qquad
    \frac{\Qtgt}{\Qsrc}=\frac{5}{12}\approx 0.417.
  }
  \label{sp:eq:touching_ratio}
\end{equation}
Under this model, the integrated concentration in the source region is $2.4$ times that in the neighboring target region, and equivalently the integrated concentration in the neighboring target region is approximately $41.7\%$ of the integrated concentration in the source region.

\subsection{Interpretation for spatial transcriptomics}
\label{sp:sec:interpretation}

The model gives a geometric baseline for the spatial distribution of a signal generated by one cell and evaluated over an adjacent cell-sized region. Its central prediction for two touching, equal-sized spherical regions is
\begin{equation}
  \frac{\text{integrated target signal}}
       {\text{integrated source signal}}
  =\frac{5}{12}.
\end{equation}
The ratio decreases with center-to-center distance as $5R/(6d)$ when the spheres remain non-overlapping. This dependence provides a simple, testable distance trend under the inverse-distance hypothesis.

For spatial transcriptomics, the result should be interpreted as a prediction about integrated concentration fields under a specified kernel, not as a universal expected transcript misassignment rate. In particular, an observed transcript count in a target cell may depend on the source cell's transcription rate, transcript-specific mobility, extracellular transport, degradation, membrane permeability, tissue preparation, probe chemistry, image segmentation, and the algorithm used to assign transcript coordinates to cells. These factors are not represented explicitly in the two-sphere calculation.

A practical use of the model is therefore as a null or baseline geometry: if the observed distance dependence differs substantially from the $1/r$ prediction, this may indicate that degradation, finite-time effects, tissue boundaries, cell-specific transport, or non-diffusive assignment errors are important. The screened kernel in \eqref{sp:eq:screened_kernel}, for example, introduces a finite length scale $\lambda$ and can be used as a more flexible extension. Kernel parameters should ideally be estimated from data using transcripts or genes with informative source-cell specificity and well-characterized neighboring-cell geometry.

\subsection{Summary}

We derived the inverse-distance kernel from the steady-state diffusion equation for a continuously emitting point source in an unbounded, homogeneous three-dimensional medium without degradation. We then used this kernel to calculate the integrated concentration generated by a uniformly populated spherical source region and accumulated in an identical neighboring target region.

For two spheres of radius $R$ whose centers are separated by $d$, the exact source-to-target integrated concentration ratio is
\begin{equation}
  \frac{\Qsrc}{\Qtgt}=\frac{6d}{5R}.
\end{equation}
For direct contact, where $d=2R$, this becomes
\begin{equation}
  \boxed{
    \frac{\Qsrc}{\Qtgt}=\frac{12}{5}=2.4,
    \qquad
    \frac{\Qtgt}{\Qsrc}=\frac{5}{12}\approx 0.417.
  }
\end{equation}
This result is an idealized geometric prediction, not a measured biological spillover fraction. Its value is to provide a transparent analytical reference against which more realistic transport kernels and spatial transcriptomics measurements can be compared.

\section{Prompt templates and examples}
\label{app:prompts}

Both tasks use one fixed wording; we do not paraphrase prompts during training. The wording follows the conventions of the C2S-Scale training templates~\citep{rizvi2026c2sscale}: an opening ``The following are $n$ cell sentences from \ldots'', one line per cell in the form \texttt{Cell~$i$:~\ldots}, and a closing line that ends with a colon. The prompt is a plain completion without a chat template, and the beginning-of-sequence token is prepended. Placeholders in braces are filled per example: \texttt{\{source\}} is ``$\langle$organ$\rangle$ tissue''; \texttt{\{ct\}} is the central cell type with a trailing ``cell(s)'' removed; distances are integer micrometers. Each neighbor line gives either ``same cell type as the central cell'' or ``$\langle$type$\rangle$ cell type''. During training the text before the gene name is shared by all genes of a group (\cref{app:efficiency}), and each gene contributes the suffix \texttt{\textvisiblespace\{GENE\} (answer up or down):} followed by the answer token and \texttt{<eos>}. The direct template keeps the phrase ``or unchanged'' from our prompt design, although the answer is binary.

\Cref{tab:prompt-info} summarizes the information in a prompt. The central cell's own expression never appears, because it defines the label, and neighbors of the central cell's type are written with the type-average sentence (\cref{sec:sentences}).

\begin{table}[h]
\centering
\caption{Information in a CS2 prompt and how it is written as text (\cref{sec:sentences}).}
\label{tab:prompt-info}
\small
\setlength{\tabcolsep}{3pt}
\begin{tabularx}{0.75\textwidth}{@{}>{\raggedright\arraybackslash}p{2.6cm}>{\raggedright\arraybackslash}X@{}}
\toprule
Information & Encoding \\
\midrule
Tissue, central type & ``from \emph{lung} tissue'', ``a central \emph{T} cell'' \\
Central cell & type-average sentence (own profile hidden) \\
Same-type neighbor & type-average sentence \\
Other-type neighbor & own sentence (top 50 genes) \\
Neighbor type & annotation text \\
Distance, contact & integer $\mu$m; ``(not) in direct contact'' \\
Target gene & gene symbol in the closing line \\
Answer & \texttt{up} or \texttt{down} \\
\bottomrule
\end{tabularx}
\end{table}

\subsection{Templates}
\begin{lstlisting}[title={Direct task}]
The following are {k+1} cell sentences from {source}: a central {ct} cell and its {k} nearest neighboring cells. The central cell and the neighboring cells of the same cell type are represented by the average expression of {ct} cells. The neighboring cells are located at the following distances from the central cell:
Cell 1: {d1}, {in direct contact|not in direct contact}, {same cell type as the central cell.|<type> cell type.}
...
Cell 10: ...
Your task is to predict whether the target gene is upregulated, downregulated, or unchanged in the central cell compared with the average expression of {ct} cells based on the gene expression of these cells.
Cell sentences of neighboring cells:
Cell 1: {GENE GENE ... (<=50 genes, own sentence, or the type-average sentence if same type)}.
...
Cell 10: ....
Central cell cell-type-average expression-derived sentence: {type-average sentence, <=50 genes}.
So the expression of the target gene in the central cell is up regulated or down regulated given the target gene of {GENE} (answer up or down): up|down<eos>
\end{lstlisting}
\begin{lstlisting}[title={Pair task}]
This is a comparison task between two central {ct} cells, Cell A and Cell B, from {source}, based on their nearest neighboring cells. The following are {kA+kB+1} cell sentences: the {kA} neighboring cells of Cell A, the {kB} neighboring cells of Cell B, and the cell-type-average sentence shared by both central cells. Both central cells and the neighboring cells of the same cell type are represented by the average expression of {ct} cells. The neighboring cells of Cell A are located at the following distances from Cell A:
Cell A1: {d}, {contact}, {same cell type as the central cells.|<type> cell type.}
...
The neighboring cells of Cell B are located at the following distances from Cell B:
Cell B1: ...
Your task is to predict whether the target gene is upregulated or downregulated in Cell A compared with Cell B based on the gene expression of these cells.
Cell sentences of neighboring cells of Cell A:
Cell A1: {genes}.
...
Cell sentences of neighboring cells of Cell B:
Cell B1: {genes}.
...
Central cell cell-type-average expression-derived sentence (shared by Cell A and Cell B): {type-average sentence}.
So the expression of the target gene in Cell A is up regulated or down regulated compared with Cell B given the target gene of {GENE} (answer up or down): up|down<eos>
\end{lstlisting}

\clearpage
\subsection{Examples}
The following examples are built from a section of the liver test dataset (central cell type: liver sinusoidal endothelial cell, annotated ``LSEC''; target gene GNPAT). They are shown only for illustration and are never used in training. The direct prompt has 1{,}719 tokens and the pair prompt 3{,}328 tokens, including the answer. Neighbors 6, 7, 9 and 10 are of the central cell's type and are therefore written with the cell-type-average sentence, identical to the central line. To save space, the sentences of Cell~A's neighbors in the pair example are elided; they are identical to Cells~1--10 of the direct example.

\begin{lstlisting}[title={Direct example (answer: up)}]
The following are 11 cell sentences from liver tissue: a central LSEC cell and its 10 nearest neighboring cells. The central cell and the neighboring cells of the same cell type are represented by the average expression of LSEC cells. The neighboring cells are located at the following distances from the central cell:
Cell 1: 9, in direct contact, Portal Hep cell type.
Cell 2: 16, in direct contact, Fibrotic Hep 1 cell type.
Cell 3: 18, in direct contact, Portal Hep cell type.
Cell 4: 18, in direct contact, HSCs cell type.
Cell 5: 23, not in direct contact, Portal Hep cell type.
Cell 6: 26, in direct contact, same cell type as the central cell.
Cell 7: 27, not in direct contact, same cell type as the central cell.
Cell 8: 27, in direct contact, Fibrotic Hep 1 cell type.
Cell 9: 28, not in direct contact, same cell type as the central cell.
Cell 10: 28, not in direct contact, same cell type as the central cell.
Your task is to predict whether the target gene is upregulated, downregulated, or unchanged in the central cell compared with the average expression of LSEC cells based on the gene expression of these cells.
Cell sentences of neighboring cells:
Cell 1: SERPINA1 POR CTH FGA AHSG RND3 GATA1 LYZ ALDOB CD38 ACSS3 SYT12 SERPINE1.
Cell 2: FGA SLC7A2 CD38 NRP1 MEIS2 LYZ LRCH1 CYP4F3 SYT12 TSKU ECHDC2 PDGFRB EXT1 SOX6 CFH RNF125 HSD17B4 CYP2A6 SERPINA1 POR CPS1 FGFR2 MFSD2A DTX1 DLGAP2 CTPS1 HNF1B ASGR2 COL1A1 GATA1 IGF1 ZNF483.
Cell 3: FGA SLC16A7 POR LYZ ASPG AHSG LURAP1L CTH ONECUT1 LEPR SERPINA1 CYP1A2 TBX21 HMGCS2 ATP9A.
Cell 4: KLRB1 EXT1 COL1A1 MEIS2 ZSWIM6 AJ009632.2 CCDC68 ADH1B PCK1 TNIK NECAB2 PLPP3 NRP1 ASS1 KRT7 POR CD37 DTX1 PDLIM5 SLC7A2 RALGAPA2.
Cell 5: DTX1 FGA SERPINA1 NRP1 POR CTH CD38 LONP2 FNIP2 ATP9A ZNF483 PAPSS2 CYP1A2 DPF3 LRCH1 EHHADH AC021242.2 ALAS1 CPS1 EXT1 ITPR2 SLC25A33 LURAP1L ZSWIM6 SLC39A14 CHST9 SLC7A2 ADH4 ONECUT1 MFSD2A LAMA4 TSKU SLC44A1 ADH1B GCLM ITGAV RND3 GATA3 MTUS2 CCDC68 TENM2 CTSB BHMT LINC00598 NSUN6 INMT GHR ASPG.
Cell 6: FGA EXT1 ADH1B CPS1 CYP2E1 SERPINA1 CYP4F3 POR SLC7A2 ONECUT1 DTX1 HSD17B4 TFPI ATP9A AHSG PCK1 FGFR2 ZSWIM6 CTH NRP1 CYP1A2 SDS HPD CHST9 KCNT2 IGF1 CFH SULT2A1 ECHDC2 COL1A1 CD38 CYP3A5 ADH4 LRCH1 IL6R EPHX1 TCF7L1 CLMN ARHGEF26 CTSB FBP1 ARSB LYZ LINC01727 PAPSS2 ALDH1A1 SLC16A7 CCDC68 CD8A SORCS2.
Cell 7: FGA EXT1 ADH1B CPS1 CYP2E1 SERPINA1 CYP4F3 POR SLC7A2 ONECUT1 DTX1 HSD17B4 TFPI ATP9A AHSG PCK1 FGFR2 ZSWIM6 CTH NRP1 CYP1A2 SDS HPD CHST9 KCNT2 IGF1 CFH SULT2A1 ECHDC2 COL1A1 CD38 CYP3A5 ADH4 LRCH1 IL6R EPHX1 TCF7L1 CLMN ARHGEF26 CTSB FBP1 ARSB LYZ LINC01727 PAPSS2 ALDH1A1 SLC16A7 CCDC68 CD8A SORCS2.
Cell 8: CLMN CYP2E1 CCDC68 AKR1D1 HMGCS1 SDS PCDH9 GNPAT FGFR2 MTUS2 ALAS1 CYP3A5 HNF4A SERPINA1 ABCB11 CYP1A2.
Cell 9: FGA EXT1 ADH1B CPS1 CYP2E1 SERPINA1 CYP4F3 POR SLC7A2 ONECUT1 DTX1 HSD17B4 TFPI ATP9A AHSG PCK1 FGFR2 ZSWIM6 CTH NRP1 CYP1A2 SDS HPD CHST9 KCNT2 IGF1 CFH SULT2A1 ECHDC2 COL1A1 CD38 CYP3A5 ADH4 LRCH1 IL6R EPHX1 TCF7L1 CLMN ARHGEF26 CTSB FBP1 ARSB LYZ LINC01727 PAPSS2 ALDH1A1 SLC16A7 CCDC68 CD8A SORCS2.
Cell 10: FGA EXT1 ADH1B CPS1 CYP2E1 SERPINA1 CYP4F3 POR SLC7A2 ONECUT1 DTX1 HSD17B4 TFPI ATP9A AHSG PCK1 FGFR2 ZSWIM6 CTH NRP1 CYP1A2 SDS HPD CHST9 KCNT2 IGF1 CFH SULT2A1 ECHDC2 COL1A1 CD38 CYP3A5 ADH4 LRCH1 IL6R EPHX1 TCF7L1 CLMN ARHGEF26 CTSB FBP1 ARSB LYZ LINC01727 PAPSS2 ALDH1A1 SLC16A7 CCDC68 CD8A SORCS2.
Central cell cell-type-average expression-derived sentence: FGA EXT1 ADH1B CPS1 CYP2E1 SERPINA1 CYP4F3 POR SLC7A2 ONECUT1 DTX1 HSD17B4 TFPI ATP9A AHSG PCK1 FGFR2 ZSWIM6 CTH NRP1 CYP1A2 SDS HPD CHST9 KCNT2 IGF1 CFH SULT2A1 ECHDC2 COL1A1 CD38 CYP3A5 ADH4 LRCH1 IL6R EPHX1 TCF7L1 CLMN ARHGEF26 CTSB FBP1 ARSB LYZ LINC01727 PAPSS2 ALDH1A1 SLC16A7 CCDC68 CD8A SORCS2.
So the expression of the target gene in the central cell is up regulated or down regulated given the target gene of GNPAT (answer up or down): up<eos>
\end{lstlisting}
\clearpage
\begin{lstlisting}[title={Pair example (answer: up)}]
This is a comparison task between two central LSEC cells, Cell A and Cell B, from liver tissue, based on their nearest neighboring cells. The following are 21 cell sentences: the 10 neighboring cells of Cell A, the 10 neighboring cells of Cell B, and the cell-type-average sentence shared by both central cells. Both central cells and the neighboring cells of the same cell type are represented by the average expression of LSEC cells. The neighboring cells of Cell A are located at the following distances from Cell A:
Cell A1: 9, in direct contact, Portal Hep cell type.
Cell A2: 16, in direct contact, Fibrotic Hep 1 cell type.
Cell A3: 18, in direct contact, Portal Hep cell type.
Cell A4: 18, in direct contact, HSCs cell type.
Cell A5: 23, not in direct contact, Portal Hep cell type.
Cell A6: 26, in direct contact, same cell type as the central cells.
Cell A7: 27, not in direct contact, same cell type as the central cells.
Cell A8: 27, in direct contact, Fibrotic Hep 1 cell type.
Cell A9: 28, not in direct contact, same cell type as the central cells.
Cell A10: 28, not in direct contact, same cell type as the central cells.
The neighboring cells of Cell B are located at the following distances from Cell B:
Cell B1: 12, in direct contact, HSCs cell type.
Cell B2: 15, in direct contact, same cell type as the central cells.
Cell B3: 15, in direct contact, same cell type as the central cells.
Cell B4: 16, in direct contact, same cell type as the central cells.
Cell B5: 17, in direct contact, HSCs cell type.
Cell B6: 19, in direct contact, HSCs cell type.
Cell B7: 23, in direct contact, HSCs cell type.
Cell B8: 23, not in direct contact, same cell type as the central cells.
Cell B9: 24, not in direct contact, Portal Hep cell type.
Cell B10: 26, not in direct contact, Fibrotic Hep 1 cell type.
Your task is to predict whether the target gene is upregulated or downregulated in Cell A compared with Cell B based on the gene expression of these cells.
Cell sentences of neighboring cells of Cell A:
[Sentences of Cells A1-A10 are identical to those of Cells 1-10 in the direct example above.]
Cell sentences of neighboring cells of Cell B:
Cell B1: COL1A1 CD74 FGA IGF1 INMT LYZ HPD.
Cell B2: FGA EXT1 ADH1B CPS1 CYP2E1 SERPINA1 CYP4F3 POR SLC7A2 ONECUT1 DTX1 HSD17B4 TFPI ATP9A AHSG PCK1 FGFR2 ZSWIM6 CTH NRP1 CYP1A2 SDS HPD CHST9 KCNT2 IGF1 CFH SULT2A1 ECHDC2 COL1A1 CD38 CYP3A5 ADH4 LRCH1 IL6R EPHX1 TCF7L1 CLMN ARHGEF26 CTSB FBP1 ARSB LYZ LINC01727 PAPSS2 ALDH1A1 SLC16A7 CCDC68 CD8A SORCS2.
Cell B3: FGA EXT1 ADH1B CPS1 CYP2E1 SERPINA1 CYP4F3 POR SLC7A2 ONECUT1 DTX1 HSD17B4 TFPI ATP9A AHSG PCK1 FGFR2 ZSWIM6 CTH NRP1 CYP1A2 SDS HPD CHST9 KCNT2 IGF1 CFH SULT2A1 ECHDC2 COL1A1 CD38 CYP3A5 ADH4 LRCH1 IL6R EPHX1 TCF7L1 CLMN ARHGEF26 CTSB FBP1 ARSB LYZ LINC01727 PAPSS2 ALDH1A1 SLC16A7 CCDC68 CD8A SORCS2.
Cell B4: FGA EXT1 ADH1B CPS1 CYP2E1 SERPINA1 CYP4F3 POR SLC7A2 ONECUT1 DTX1 HSD17B4 TFPI ATP9A AHSG PCK1 FGFR2 ZSWIM6 CTH NRP1 CYP1A2 SDS HPD CHST9 KCNT2 IGF1 CFH SULT2A1 ECHDC2 COL1A1 CD38 CYP3A5 ADH4 LRCH1 IL6R EPHX1 TCF7L1 CLMN ARHGEF26 CTSB FBP1 ARSB LYZ LINC01727 PAPSS2 ALDH1A1 SLC16A7 CCDC68 CD8A SORCS2.
Cell B5: COL1A1 CYP4F3 GLUL IL17RB SLC7A2 HSD11B1 ABCC2 HSD17B4 LINC01727 ATP9A AHSG ASS1 RND3 CYP2E1 GLDC IGF1 IGSF23 FOXA3 EXT1 CLIP1 RHOBTB1 ZSWIM6 FGG.
Cell B6: COL1A1 CD74 FAM174B SLC7A2 ONECUT1 DTX1 ALDH1L1 TCF7L1 DNASE1L3 ABCC2 KCNT2 MYRIP ABCA13 AHSG GAREM1 TACC1 HPD TBX21 LURAP1L MAP3K5 AHCYL1 SAMHD1 GFOD1 ARHGEF26 SCN9A KRT7 MFSD2A ARSB IL17RB INMT TENM1 SYT7 HMGCS1.
Cell B7: COL1A1 CD74 CYP4F3 EXT1 CTSB EPHB1 SERPINA1 CYP2E1 LURAP1L SORCS2 ONECUT1 DTX1 SULT2A1 FGA TACC1 PIR ASS1 CP INMT XDH FOXA2 KLRB1 TFPI SLC20A2 SPATA6L ABCB11 LPA CD8A SLC7A2 LYZ CYP2B6 NRP1 HAL CHST9 GRK3 ADH1B PCK1 ATP9A CLMN IL4R BHLHE40 ECHDC2 KCNT2 TENM1 ABCA1 FGFR2 HSD17B2 SLC25A33 SDS PRKCE.
Cell B8: FGA EXT1 ADH1B CPS1 CYP2E1 SERPINA1 CYP4F3 POR SLC7A2 ONECUT1 DTX1 HSD17B4 TFPI ATP9A AHSG PCK1 FGFR2 ZSWIM6 CTH NRP1 CYP1A2 SDS HPD CHST9 KCNT2 IGF1 CFH SULT2A1 ECHDC2 COL1A1 CD38 CYP3A5 ADH4 LRCH1 IL6R EPHX1 TCF7L1 CLMN ARHGEF26 CTSB FBP1 ARSB LYZ LINC01727 PAPSS2 ALDH1A1 SLC16A7 CCDC68 CD8A SORCS2.
Cell B9: SERPINA1 SPATA6L ASGR2 CD38 SDS BAIAP2L1 EXT1 FGFR2 SCP2 CTSB SORCS2 ALDOB LRCH1 TRAM2 LONP2 IL17RB ZC3H13 ABCB11 HSD17B4 PRICKLE2 EPHB1 CYP4F3 CTH ARHGEF26 MGLL INSIG1 ALDH1A1 FGA CD5L ATP9A KCNT2 POR FGL1 PAPSS2 TM4SF4 DENND4A SLC7A2.
Cell B10: EXT1 FGA HSD17B4 ONECUT1 SLC7A2 CTSB SLCO1B3 ASGR2 LURAP1L CMYA5 IGF1 CYP1A2 ATP9A VMP1 FIRRM PCK1 BHMT POR HNF1B TENM1 PRICKLE2 BMAL2 ZSWIM6 HSD17B2 SERPINA1 EPHX1 DTX1 LRCH1 CYP4F3 CYP2B6 ADH4 UGT2B10 TNIK CLMN.
Central cell cell-type-average expression-derived sentence (shared by Cell A and Cell B): FGA EXT1 ADH1B CPS1 CYP2E1 SERPINA1 CYP4F3 POR SLC7A2 ONECUT1 DTX1 HSD17B4 TFPI ATP9A AHSG PCK1 FGFR2 ZSWIM6 CTH NRP1 CYP1A2 SDS HPD CHST9 KCNT2 IGF1 CFH SULT2A1 ECHDC2 COL1A1 CD38 CYP3A5 ADH4 LRCH1 IL6R EPHX1 TCF7L1 CLMN ARHGEF26 CTSB FBP1 ARSB LYZ LINC01727 PAPSS2 ALDH1A1 SLC16A7 CCDC68 CD8A SORCS2.
So the expression of the target gene in Cell A is up regulated or down regulated compared with Cell B given the target gene of GNPAT (answer up or down): up<eos>
\end{lstlisting}

\clearpage
\section{Training details and hyperparameters}
\label{app:training}

\subsection{Examples}
\paragraph{Direct examples.}
Every training cell with at least one up or down label forms one direct prompt that carries all of its labeled genes as closing lines, split into groups of at most 1{,}024 genes. Every up or down entry is therefore used exactly once per epoch as a direct example. Neutral entries are not used as direct targets.

\paragraph{Pair examples.}
For each cell $A$, we keep the set $R$ of its labeled genes that are still unpaired. In each of at most two rounds, we draw 32 candidate partners uniformly from the cells of the same type in the same section, excluding $A$. For each candidate $B$ we count the genes $g\in R$ that form a valid pair. A pair is valid when the labels are up vs.\ down, up vs.\ neutral or down vs.\ neutral, $A$ is labeled up or down, and the normalized expression differs, $u_{Ag}/\sum_{g'}u_{Ag'}\neq u_{Bg}/\sum_{g'}u_{Bg'}$, which is checked exactly on integer counts. We skip the gene for this pair if the two values are equal, even when one label is neutral. The best-covering candidate (ties broken at random) becomes a partner, its valid genes form one pair prompt, and they are removed from $R$. Genes still unpaired after two rounds receive no pair example; capping the rounds bounds the number of pair prompts, which dominate the cost of the pair task. With probability $0.5$ the prompt presents the partner as Cell~A, and the answer is flipped accordingly. On the training set this yields 423.8M pair examples for 898.7M labeled entries. Of these, 62.5\% are up vs.\ down, 18.1\% up vs.\ neutral and 19.4\% down vs.\ neutral.

\paragraph{Batches and steps.}
A batch holds 8 cells from 4 datasets. Datasets are allocated to batches with deficit counters, so that each dataset's share of every part of the epoch matches its share of training cells. All prompts of a cell (direct and pair) stay in the same batch, and batch order is shuffled. One epoch of the training set has 873{,}937 batches, and one optimizer step processes $\lfloor 873{,}937/800\rceil\approx1{,}092$ batches, i.e.\ about 8.7k cells and 1.65M examples. Within a step, prompts are distributed across GPUs by estimated token count (longest-processing-time-first, 2--4\% imbalance) and packed first-fit-decreasing into micro-batches of at most 200k tokens, about 229 per GPU per step. Gradients are accumulated over all micro-batches and synchronized once per step. Each micro-batch's loss is divided by the step's \emph{global} example count, so the update equals that of \cref{eq:loss} on the full step, independent of how the step is split across GPUs and micro-batches.

\subsection{Optimization, checkpointing and model selection}
\Cref{tab:hparams} lists all hyperparameters. The learning rate of decoder layer $i\in\{0,\dots,25\}$ is $\eta\cdot0.95^{25-i}$, and the tied input/output embedding uses $\eta\cdot0.95^{26}$. Lower layers, which hold the pretrained gene and token representations, thus move less than the upper layers that must learn the new task.

Every 100 steps we evaluate the complete validation set, that is every labeled entry of the two held-out validation datasets (\cref{tab:examples}) and the pair examples built from them. For checkpoint selection only, we average four validation measures with equal weight. These are corrected AUROC for direct predictions (\cref{eq:corrected}), ordinary AUROC for pair comparisons and balanced accuracy for each task. The pair task already compares two cells matched on section, cell type and gene. We report only corrected AUROC for the direct task on the test datasets. Training is scheduled for one full epoch (800 steps). Early stopping guards against overfitting to the training datasets: an evaluation counts as bad if its score is more than 0.003 below the best score so far, and three consecutive bad evaluations end training. The tolerance absorbs evaluation noise, and the patience prevents a single bad evaluation from ending training. The checkpoint with the best score is the final model.

\begin{table}[htbp]
\centering
\caption{Hyperparameters of CS2.}
\label{tab:hparams}
\small
\begin{fittabular}{@{}ll@{}}
\toprule
Setting & Value \\
\midrule
\multicolumn{2}{@{}l}{\emph{Model}} \\
Base model & C2S-Scale-2B: Gemma-2, 2.61B parameters, 26 layers, hidden size 2{,}304 \\
Context / sliding window & 8{,}192 / 4{,}096 tokens (alternating layers) \\
Final-logit / attention soft-cap & 30 / 50 \\
Trainable parameters & all (full fine-tuning) \\
\midrule
\multicolumn{2}{@{}l}{\emph{Optimization}} \\
Optimizer & AdamW, $\beta=(0.9,0.999)$, $\epsilon=10^{-8}$ \\
Peak learning rate $\eta$ & $8\times10^{-6}$ (top layer) \\
Layer-wise decay & 0.95 \\
Weight decay & 0.01 (weight matrices only) \\
Schedule & linear warm-up for 24 steps (3\%), cosine to 0 at step 800 \\
Gradient clipping & 1.0 (global norm) \\
Loss & full-vocabulary cross-entropy on answer and \texttt{<eos>} (\cref{eq:loss}) \\
Precision & fp32 master weights and optimizer state, bf16 autocast, TF32 \\
Seeds & 3 independent training seeds, fixed evaluation (data sampling seed 2026) \\
\midrule
\multicolumn{2}{@{}l}{\emph{Batching and hardware}} \\
Batch / step & 8 cells from 4 datasets / $\approx$1{,}092 batches ($\approx$8.7k cells, 1.65M examples) \\
Micro-batch & $\le$200k tokens per GPU; gradient accumulation ($\approx$229 micro-batches per GPU per step) \\
GPUs & 2, data parallel (NVIDIA H200 or B200) \\
Steps & 800 (one epoch) \\
\midrule
\multicolumn{2}{@{}l}{\emph{Validation}} \\
Validation set & 2 held-out datasets, evaluated in full (140.2M direct examples) \\
Frequency / score & every 100 steps / mean of the four validation measures above \\
Early stopping & tolerance 0.003, patience 3 evaluations \\
\bottomrule
\end{fittabular}
\end{table}

\FloatBarrier
\section{Training acceleration and compute}
\label{app:efficiency}

\subsection{Prefix sharing}
A \emph{group} is one prompt of $P$ tokens followed by closing lines for $n$ target genes, each of $s$ tokens: the gene name, the answer cue, the answer token and \texttt{<eos>}. Every token carries a document index (its packed sequence segment), a segment index (0 for the prompt, $1,\dots,n$ for the closing lines) and a position index. Closing line $m$ takes positions $P,\dots,P+s-1$, continuing from the end of the prompt. Query token $t$ may attend to key token $t'$ if and only if
\begin{equation*}
  \mathrm{doc}(t')=\mathrm{doc}(t),\quad t'\le t,\quad
  \mathrm{seg}(t')\in\{0,\mathrm{seg}(t)\},
\end{equation*}
together with the 4{,}096-token sliding window on local layers. Because Gemma-2 uses rotary position embeddings and causal attention, each closing line computes exactly the hidden states it would have as the continuation of a standalone prompt. Prefix sharing therefore changes the cost but not the function. The token cost of a group drops from $n(P+s)$ to $P+ns$. A least-squares fit to the estimated token count of each training group gives $P\approx1{,}920$ and $s\approx13.7$ for direct groups ($\bar{n}=128$), and $P\approx3{,}630$ and $s\approx17.2$ for pair groups ($\bar{n}=31$). By this estimate, a training epoch has $8.3\times10^{10}$ instead of $3.3\times10^{12}$ tokens, a 39-fold reduction (67$\times$ direct, 27$\times$ pair). Even when each prompt is shared among only 8 genes, prefix sharing is 4.6$\times$ faster in wall-clock time at an equal number of examples (20.6 vs.\ 4.5 examples\,s$^{-1}$ on two H200 GPUs). Without sharing, our batch sizes would not fit in GPU memory.

Two further details keep the packed computation cheap. Block masks are built directly from per-block summaries of the document and segment indices, taking about 2\,ms per micro-batch instead of 0.02--10\,s for exhaustive construction, and they produce identical block sets. Packed lengths are rounded up to $\sim$60 geometrically spaced sizes (ratio 1.0625, about 3\% padding), so the static-shape kernels compile once per size. Padding tokens attend only to themselves.

\subsection{Attention kernels and throughput}
\Cref{tab:speed} summarizes the measured effect of each component. Attention accounts for about half of GPU time in a 120k-token micro-batch (51\%, with 39\% in the backward pass). On B200 GPUs, the FlashAttention-4 backend of FlexAttention computes forward and backward attention 2.85$\times$ faster than the Triton backend (11.5 vs.\ 32.8\,ms at 68k tokens). Its outputs and gradients match within 0.17\% relative $L_2$ error. On H200 GPUs FlashAttention-4 is not applicable, because its Hopper kernel for head dimension 256 requires key blocks that are multiples of 80 tokens, while our masks use 128-token blocks. We therefore use the Triton backend there. Throughput measured during training is 42.8k tokens\,s$^{-1}$ per B200 and 16.1k per H200, a ratio of 2.67.

\begin{table}[ht!]
\centering
\caption{Training accelerations, measured speed-ups and exactness checks. Throughputs are tokens per second per GPU.}
\label{tab:speed}
\footnotesize
\setlength{\tabcolsep}{4pt}
\begin{tabularx}{\textwidth}{@{}>{\raggedright\arraybackslash}p{3.3cm}>{\raggedright\arraybackslash}X>{\raggedright\arraybackslash}p{3.6cm}>{\raggedright\arraybackslash}p{4.1cm}@{}}
\toprule
Component & What it does & Measured speed-up & Exactness check \\
\midrule
Prefix sharing & Encodes each prompt once; one closing line per gene; block-sparse mask & 39$\times$ fewer tokens (67$\times$ direct, 27$\times$ pair); 4.6$\times$ wall-clock at 8 genes per prompt & vs.\ independent prompts: logit-difference corr.\ $\ge$0.995, gradient cosine $\ge$0.9996, cross-entropy within 1.2\% (bf16) \\
Large packed micro-batches & Up to $\sim$230k-token sequences of many groups & -- & vs.\ 30k-token pieces: corr.\ 0.99996, gradient cosine $\ge$0.9998 \\
Fast block masks & Masks from per-block summaries & $\sim$2\,ms vs.\ 0.02--10\,s per micro-batch & identical block sets \\
Length buckets & Geometric padding, self-attending pads & one compilation per bucket; $\sim$3\% padding & pads invisible to real tokens \\
\texttt{torch.compile} per layer & Fuses element-wise operations & 1.17$\times$ (15.9k $\to$ 18.6k) & identical training losses over 300 steps \\
FlashAttention-4 (B200) & FlexAttention with FA4 kernels & 2.85$\times$ attention; 42.8k vs.\ 15.9k end-to-end (2.7$\times$) & rel.\ $L_2\le$0.17\%; same validation loss as Triton \\
Triton FlexAttention (H200) & Fallback kernels & 16.1k & same evaluation as on B200 \\
\bottomrule
\end{tabularx}
\end{table}

\FloatBarrier
\subsection{Compute accounting}
We count FLOPs as $6NT$ for the forward and backward passes, where $T$ is the number of processed tokens and $N=2.02$B is the number of non-embedding parameters. The output projection (0.59B parameters, tied to the input embedding) is evaluated only at the two loss positions of each example, so we add it separately. We also add attention FLOPs computed from the packed mask structure. Activation checkpointing recomputes the forward pass, which adds one further forward ($2NT$). \Cref{tab:compute} reports the compute of one full training epoch (800 steps). An epoch has $1.32\times10^{9}$ examples at a measured average of 57.2 tokens per example, prompts included, so $T=7.6\times10^{10}$; the token estimate in \cref{app:data} is about 10\% higher. GPU-hours are $T$ divided by the throughput measured during training (42.8k tokens\,s$^{-1}$ per B200, 16.1k per H200). They cover the optimizer steps and exclude checkpoint saving and the periodic validation evaluations. Generating the labels with GITIII took a further 6.6 GPU-hours (\cref{app:labels}).

\begin{table}[ht!]
\centering
\caption{Training compute of CS2 for one full epoch with one seed. Model FLOPs include attention and the output projection; ``with recomp.'' adds activation recomputation. GPU-hours are given for training entirely on H200 or entirely on B200 GPUs.}
\label{tab:compute}
\small
\begin{fittabular}{@{}lrrrrrr@{}}
\toprule
Model & Steps & Tokens & Model FLOPs & With recomp. & H200 GPU-hours & B200 GPU-hours \\
\midrule
CS2 & 800 & $7.6\times10^{10}$ & $1.0\times10^{21}$ & $1.3\times10^{21}$ & 1{,}310 & 490 \\
\bottomrule
\end{fittabular}
\end{table}

\clearpage
\section{Cell types and predictions in the two case studies}\label{app:casestudy}

\begin{figure}[H]
\centering
\includegraphics[width=\linewidth,height=0.745\textheight,keepaspectratio]{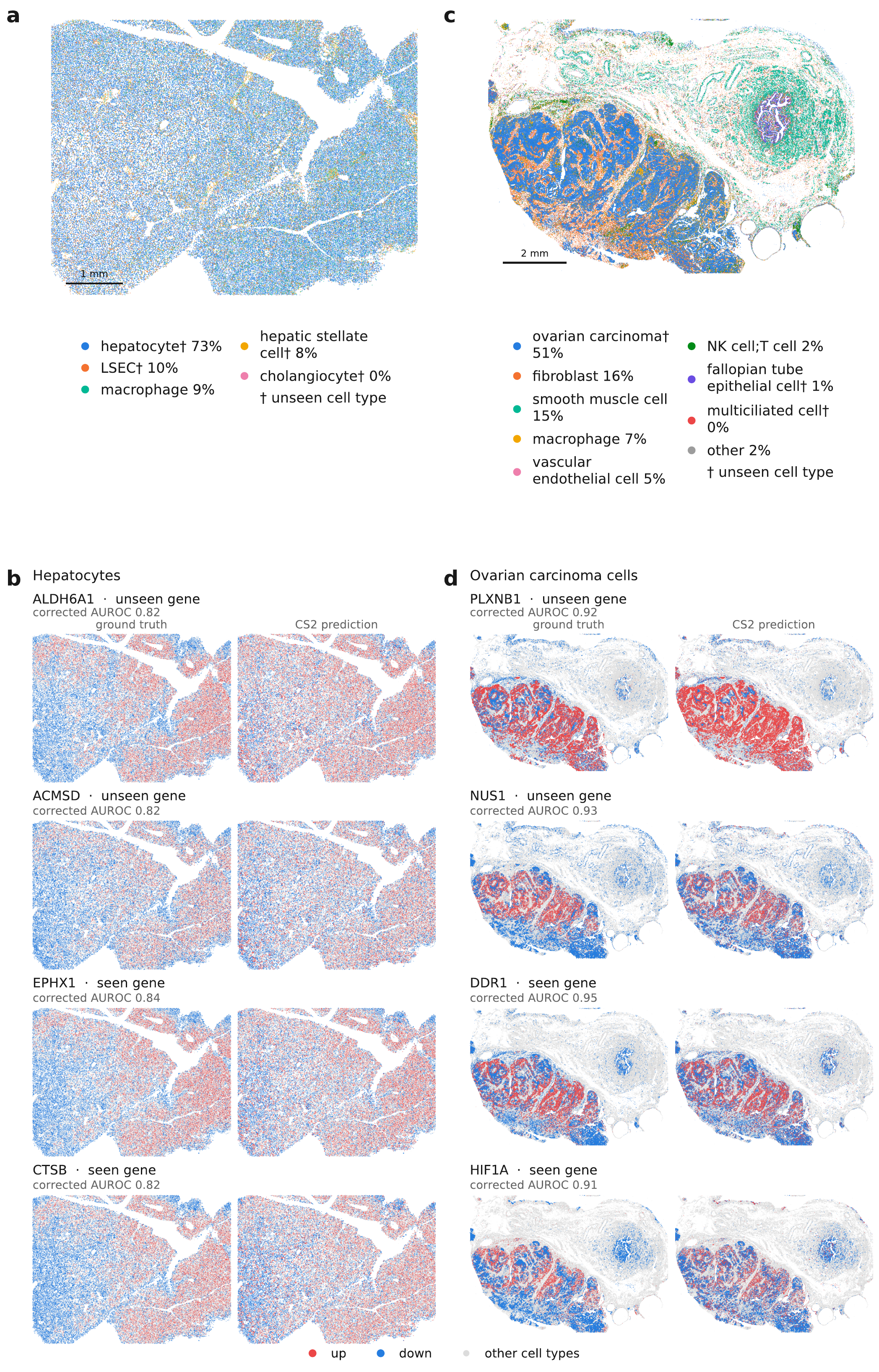}
\caption{Full-section cell types and predictions. \textbf{a}, fibrotic liver (\texttt{AM066\_batch5}, 124{,}154 cells, scale bar 1\,mm). \textbf{c}, ovarian cancer (406{,}611 cells, scale bar 2\,mm). Daggers mark unseen cell types as defined in \cref{tab:celltypes}. \textbf{b}, hepatocytes (\textit{ALDH6A1}, \textit{ACMSD}, \textit{EPHX1}, \textit{CTSB}). \textbf{d}, ovarian carcinoma cells (\textit{PLXNB1}, \textit{NUS1}, \textit{DDR1}, \textit{HIF1A}). Each row shows filtered labels (left), CS2 predictions (right) and corrected AUROC for all labeled cells of that type. Red and blue indicate up- and downregulation, respectively. Gray marks other cell types. The first two genes in each tissue were unseen during spatial post-training.}
\label{fig:casestudy}
\end{figure}

\clearpage
\section{Prompt formats of the ablation study}
\label{app:ablationprompts}

The prompt ablations use the direct template in \cref{app:prompts} and the same three CS2 checkpoints. The examples use one liver sinusoidal endothelial cell (LSEC) from the held-out liver dataset.

\subsection{No cell-type names}
\label{app:notypes}
We omit each neighbor's cell-type annotation and retain its distance, contact flag and cell sentence.
\begin{lstlisting}[basicstyle=\ttfamily\fontsize{8}{9}\selectfont]
The following are 11 cell sentences from liver tissue: a central LSEC cell and its 10 nearest neighboring cells. The central cell and the neighboring cells of the same cell type are represented by the average expression of LSEC cells. The neighboring cells are located at the following distances from the central cell:
Cell 1: 11, in direct contact.
Cell 2: 12, in direct contact.
Cell 3: 15, in direct contact.
Cell 4: 19, in direct contact.
Cell 5: 19, not in direct contact.
Cell 6: 19, in direct contact.
Cell 7: 21, in direct contact.
Cell 8: 22, not in direct contact.
Cell 9: 22, not in direct contact.
Cell 10: 23, in direct contact.
Your task is to predict whether the target gene is upregulated, downregulated, or unchanged in the central cell compared with the average expression of LSEC cells based on the gene expression of these cells.
Cell sentences of neighboring cells:
Cell 1: ALDOB FGFR2 CCDC68 IGF1 FGA DTNA CD38 SORCS2 GZMB TTC7A SLC7A2 ALAS1 MAP4 PRKCE CYP4F3 EXT1 AHNAK DTX1 GLIS3 NRP1 GLS2 ABCA1 LDLR KCNT2 PCK1 ALDH6A1 SLC2A9 LONP2 IGSF23 SERPINA1 ESRRG SLC38A4 ASPG GLUL CYP2E1 CDK6 RALGAPA2 CYP2A6 PNPLA3 CYP3A5 CD2 ARSB HSD11B1 ASGR2 G6PC1 MIR646HG APBB2 HPD SDS AHCYL1.
Cell 2: ALDOB HSD17B4 ASS1 CYP2E1 BHLHE40 APBB2 TTC7A ALAS1 NRP1 EPHB1 AHCYL1 POR PLPP3 LINC01344 CDK6 HNF4A IGF1 CD38 BHMT TCF7L1 SULT2A1 SCN9A CYP2A6 FGFR2 ARHGEF28 ONECUT1.
Cell 3: ALDOB EXT1 CTSB ESRRG DTX1 CD4 SLC7A2 PPM1L CFH ATP9A ZSWIM6 MTUS2 LYZ ITGAV COL1A1 ALDH6A1 LURAP1L CPS1 CD5L POR IGF1 MEIS2 CTPS1 ADH1B.
Cell 4: FGFR2 HPD ADH1B ALDOB EXT1 LDLR CCDC68 SLC7A2 POR CPS1 PCK1 CYP3A5 DTNA CTPS1 AHCYL1 ARSB CD38 CFH ATP9A CYP2E1 SLC16A7 CYP2A6 RHOBTB1 DTX1 MTUS2 APBB2 CYP2B6 BHMT ALAS1 SORCS2 AKR1D1 LURAP1L SDS IGF1 CDK6 PRKCE SLC2A9 TFPI AHNAK RALGAPA2 ZSWIM6 TTC7A PRICKLE2 SNTG1 GZMB MEIS2 IGSF23 SLC38A4 ONECUT1 GAREM1.
Cell 5: FGFR2 HPD ADH1B ALDOB EXT1 LDLR CCDC68 SLC7A2 POR CPS1 PCK1 CYP3A5 DTNA CTPS1 AHCYL1 ARSB CD38 CFH ATP9A CYP2E1 SLC16A7 CYP2A6 RHOBTB1 DTX1 MTUS2 APBB2 CYP2B6 BHMT ALAS1 SORCS2 AKR1D1 LURAP1L SDS IGF1 CDK6 PRKCE SLC2A9 TFPI AHNAK RALGAPA2 ZSWIM6 TTC7A PRICKLE2 SNTG1 GZMB MEIS2 IGSF23 SLC38A4 ONECUT1 GAREM1.
Cell 6: COL1A1 CFH PPM1L ALDOB CTPS1 PCK1 PRKCE TTC7A HSD11B1 SLC38A4 SLC7A2 LPA PRICKLE2 IGF1 RHOBTB1 DTNA CPS1 GC RASGEF1B.
Cell 7: FGFR2 HPD ADH1B ALDOB EXT1 LDLR CCDC68 SLC7A2 POR CPS1 PCK1 CYP3A5 DTNA CTPS1 AHCYL1 ARSB CD38 CFH ATP9A CYP2E1 SLC16A7 CYP2A6 RHOBTB1 DTX1 MTUS2 APBB2 CYP2B6 BHMT ALAS1 SORCS2 AKR1D1 LURAP1L SDS IGF1 CDK6 PRKCE SLC2A9 TFPI AHNAK RALGAPA2 ZSWIM6 TTC7A PRICKLE2 SNTG1 GZMB MEIS2 IGSF23 SLC38A4 ONECUT1 GAREM1.
Cell 8: SLC7A2 CPS1 EXT1 HPD POR HAL FGFR2 TFPI IGSF23 TXNRD1 ALDH1L1 IL17RB MAN1A1 XDH ARSB ASPG CYP3A5 MAML3 PCK1 RASGEF1B CTPS1 ADH1B ALDH1A1 CAP2 BHMT GCLM CYP4F3 APBB2 CYP2B6 ASGR2 ASS1 SERPINA1 ATP9A DTX1 COL1A1 NECAB2 EPHX1 CYP1A2.
Cell 9: ALDOB CCDC68 FGFR2 ADH1B TM7SF2 EXT1 PRICKLE2 SLC16A7 CYP2B6 DTNA ATP9A TENM2 ALDH1L1 RHOBTB1 TDO2 LDLR CTPS1 AKR1D1 HAL CD68 GFOD1 PPARGC1A HMGCS1 ASGR2 APBB2 DPP4 ABCC2 IGSF23 FAM174B SYT12 MTUS2 MEIS2 TXNRD1 XDH GLIS3 SLC2A9 ACSS2 CPS1 CPB2-AS1 CHST9 AFF3 SORCS2 RHBG LURAP1L TSKU GC ALDH1A1 IL6R PTPRM GATA6.
Cell 10: ALDOB RALGAPA2 CYP3A5 FGFR2 AKR1D1 CPS1 CCDC68 PRKCE LDLR HPD TFPI CYP2A7 CD5L CD2 EXT1 P4HA1 PCK1 TM7SF2 FDFT1 LINC00886 ADH1B SERPINA1 DTX1 CYP1A2 TNIK NECAB2 SDS BHMT TTC7A GZMB AHNAK SPARCL1 SLC16A7 IL17RB LAMC1 CYP2E1 KLRB1 LINC01482 COL1A1 ARSB LAMB1 PARD3B IL6R DTNA SNTG1 PDLIM5 IL4R IGSF23 MFSD2A CYP2B6.
Central cell cell-type-average expression-derived sentence: FGFR2 HPD ADH1B ALDOB EXT1 LDLR CCDC68 SLC7A2 POR CPS1 PCK1 CYP3A5 DTNA CTPS1 AHCYL1 ARSB CD38 CFH ATP9A CYP2E1 SLC16A7 CYP2A6 RHOBTB1 DTX1 MTUS2 APBB2 CYP2B6 BHMT ALAS1 SORCS2 AKR1D1 LURAP1L SDS IGF1 CDK6 PRKCE SLC2A9 TFPI AHNAK RALGAPA2 ZSWIM6 TTC7A PRICKLE2 SNTG1 GZMB MEIS2 IGSF23 SLC38A4 ONECUT1 GAREM1.
So the expression of the target gene in the central cell is up regulated or down regulated given the target gene of <gene> (answer up or down):
\end{lstlisting}

\subsection{No contact flags}
This ablation removes contact flags from the first neighbor block in \cref{app:notypes}. The opening, task description, cell sentences and question are identical.

\begin{lstlisting}[title={No contact flags}]
Cell 1: 11, Fibrotic Hep 1 cell type.
Cell 2: 12, Fibrotic Hep 1 cell type.
Cell 3: 15, Fibrotic Hep 2 cell type.
Cell 4: 19, same cell type as the central cell.
Cell 5: 19, same cell type as the central cell.
Cell 6: 19, HSCs cell type.
Cell 7: 21, same cell type as the central cell.
Cell 8: 22, Fibrotic Hep 2 cell type.
Cell 9: 22, Fibrotic Hep 1 cell type.
Cell 10: 23, Fibrotic Hep 1 cell type.
\end{lstlisting}

\subsection{No neighbor cell sentences}
The first block retains each neighbor's distance, contact flag and cell type. In the second block, the gene list after each numbered label is empty. The type-average sentence for the central cell remains in place.

\begin{lstlisting}[title={Cell-sentence block without neighbor gene lists}]
Cell sentences of neighboring cells:
Cell 1:
...
Cell 10:
Central cell cell-type-average expression-derived sentence: {type-average sentence, <=50 genes}.
\end{lstlisting}

\subsection{Number of neighbors}
For $k=1$, 2 or 5, we keep the first $k$ neighbors in both blocks of the original direct template. The opening sentence specifies $k+1$ cell sentences and $k$ nearest neighbors.

\subsection{Blank neighbors (control)}
We evaluate the blank-neighbor control separately with each of the three full CS2 checkpoints trained with different random seeds and report the mean and standard deviation across checkpoints. We leave all ten numbered lines empty after the colon in both parts of the prompt. This removes each neighbor's distance, contact flag, cell type and gene list. The central cell's type-average sentence remains in the prompt.

\begin{lstlisting}[title={Control template}]
The following are 11 cell sentences from {source}: a central {ct} cell and its 10 nearest neighboring cells. The central cell and the neighboring cells of the same cell type are represented by the average expression of {ct} cells. The neighboring cells are located at the following distances from the central cell:
Cell 1:
Cell 2:
Cell 3:
Cell 4:
Cell 5:
Cell 6:
Cell 7:
Cell 8:
Cell 9:
Cell 10:
Your task is to predict whether the target gene is upregulated, downregulated, or unchanged in the central cell compared with the average expression of {ct} cells based on the gene expression of these cells.
Cell sentences of neighboring cells:
Cell 1:
Cell 2:
Cell 3:
Cell 4:
Cell 5:
Cell 6:
Cell 7:
Cell 8:
Cell 9:
Cell 10:
Central cell cell-type-average expression-derived sentence: {type-average sentence, <=50 genes}.
So the expression of the target gene in the central cell is up regulated or down regulated given the target gene of {GENE} (answer up or down): up|down<eos>
\end{lstlisting}

\subsection{Training ablations}
Both training ablations used the same 21 datasets and spatial post-training protocol as full CS2 (\cref{app:training}). In the pretraining ablation, we initialized from Gemma~2 2B~\citep{gemmateam2024gemma2} in place of C2S-Scale. In the filtering ablation, we retained C2S-Scale and assigned training labels from observed expression deviations without requiring agreement with GITIII or applying the spillover filter. We evaluated both variants on the same filtered and raw test labels as CS2. The two models evaluated without spatial post-training are separate baselines (\cref{tab:ablation}).

\FloatBarrier
\section{Training sets of the data-scaling study}
\label{app:scalingdata}

The data-scaling runs of \cref{tab:ablation} use a nested sequence of training sets: the four-dataset set is contained in the seven-dataset set, which is contained in the fourteen-dataset set, which is contained in the full training set of 21 datasets used by CS2. Each expansion changes the mix of studies and the amount of computation as well as the number of training examples. The subsets were drawn under two constraints. No dataset with more than one million cells enters, so that no single study dominates a small set. The seven-dataset set is a stratified draw across the three platforms (three Xenium, two CosMx, two MERFISH); the four-dataset set keeps four of its seven, each contributing at least an eighth of the labeled cells, so that one training batch can hold all four. \Cref{tab:app-scaling-sets} lists the datasets by the smallest set that contains them; names and sources are those of \cref{tab:datasets}.

\begin{table}[H]
\centering
\caption{The nested training sets of the data-scaling study. Run labels 10\%, 20\%, 40\% and 60\% correspond to 4, 7, 14 and 21 datasets, respectively. Each row lists the datasets that enter at that size; a run with $n$ datasets is trained on all rows up to and including its own. Cells are the cells with at least one labeled gene and entries the labeled (cell, gene) pairs, both cumulative.}
\label{tab:app-scaling-sets}
\small
\setlength{\tabcolsep}{5pt}
\begin{tabularx}{\textwidth}{@{}rrrX@{}}
\toprule
Datasets & Cells & Entries & Datasets entering at this size \\
\midrule
4 & 0.72M & 68.4M & Fang2022 Cortex; Figshare32810471 UC cohort2; GSE349189 Lung; SEAAD HPF MEC \\
\addlinespace[2pt]
7 & 1.54M & 134.3M & GSE345644 Bladder; SEAAD MTG; Zenodo23270996 RA Synovium \\
\addlinespace[2pt]
14 & 3.92M & 476.3M & GSE301280 Acne; GSE305393 BrainTumor; GSE328692 RCC; GSE335962 BoneMarrow; GSE345643 RV Heart; SEAAD CaH; Zenodo8206638 AD Cortex \\
\addlinespace[2pt]
21 (CS2) & 6.99M & 898.7M & GSE280634 PDAC; GSE303070 CRC; GSE308624 Gastric; GSE337336 MF; HMBA BG; Qian2025 DevCortex; Zenodo17229782 BRCA1 Breast \\
\bottomrule
\end{tabularx}
\end{table}

\FloatBarrier
\section{Compute of the data-scaling runs}
\label{app:scalingcompute}

Each data-scaling run is trained with the recipe of \cref{app:training}, for one epoch over its own training set. The compute therefore scales with the number of tokens the run consumes, which is not exactly proportional to the number of training entries: prefix sharing (\cref{app:efficiency}) amortizes one prompt over all the genes asked about the same cell, and its efficiency depends on how many labeled genes a cell has, which differs between datasets. \Cref{tab:app-scaling-compute} converts the tokens of one full epoch into model FLOPs and GPU-hours exactly as \cref{tab:compute} does for CS2: $1.34\times10^{10}$ model FLOPs per token, $1.78\times10^{10}$ with activation recomputation, and GPU-hours from the measured throughputs of $16.06$k tokens/s per H200 and $42.8$k tokens/s per B200.

Checkpoint selection is counted separately and costs the same in every run. All four train for 800 optimizer steps and score the complete validation set at the start and after every 100th step, so each run makes the same nine evaluation passes over the same validation set, $1.1\times10^{11}$ tokens in all. An evaluation token costs one forward pass, $4.5\times10^{9}$ model FLOPs, and we convert it at the same hardware efficiency as training, $64$k tokens/s per H200 and $171$k per B200. The cost is therefore flat in the size of the training set and dominates the small runs: the four-dataset run spends four times as long selecting its checkpoint as training. Checkpoint saving is excluded throughout.

\begin{table}[H]
\centering
\caption{Estimated compute of the data-scaling runs for one seed, one full epoch each. Training FLOPs are given with activation recomputation; evaluation is forward-only and identical in every run. GPU-hours are the same work expressed on either accelerator, not a sum. The training columns in the bottom row correspond to \cref{tab:compute}.}
\label{tab:app-scaling-compute}
\small
\setlength{\tabcolsep}{5pt}
\begin{fittabular}{@{}rrrrrrrrr@{}}
\toprule
& & \multicolumn{3}{c}{Training} & \multicolumn{2}{c}{Checkpoint selection} & \multicolumn{2}{c}{Total GPU-hours} \\
\cmidrule(lr){3-5}\cmidrule(lr){6-7}\cmidrule(l){8-9}
Datasets & Entries & Tokens & FLOPs & H200-h & FLOPs & H200-h & H200 & B200 \\
\midrule
4 & 68.4M & $7.1\times10^{9}$ & $1.3\times10^{20}$ & 123 & $4.9\times10^{20}$ & 470 & 595 & 223 \\
7 & 134.3M & $1.5\times10^{10}$ & $2.7\times10^{20}$ & 259 & $4.9\times10^{20}$ & 470 & 731 & 274 \\
14 & 476.3M & $4.0\times10^{10}$ & $7.1\times10^{20}$ & 692 & $4.9\times10^{20}$ & 470 & 1{,}164 & 437 \\
21 (CS2) & 898.7M & $7.6\times10^{10}$ & $1.3\times10^{21}$ & 1{,}310 & $4.9\times10^{20}$ & 470 & 1{,}780 & 668 \\
\bottomrule
\end{fittabular}
\end{table}

For one seed, the four scales together cost an estimated $4{,}270$ H200 GPU-hours, roughly $2.4$ times the cost of the largest run. Component costs and totals in \cref{tab:app-scaling-compute} are approximate.

\section{Raw-label comparisons and transfer across studies}
\label{app:ceiling}

To obtain the raw-label validation scores in \cref{tab:zeroshot}, we trained separate models on each of the five studies held out from CS2. We used GITIII~\citep{xiao2026gitiii} and the linear, multilayer perceptron (MLP) and graph convolutional network (GCN) variants of NCEM~\citep{fischer2023ncem}. We split the cells within each study into 80\% for training and 20\% for validation. We used the configurations and hyperparameters of the original GITIII and NCEM repositories, replacing the original loss with binary cross-entropy for up- versus downregulation.

The target $y_{ig}$ is 1 for a raw up label and 0 for a raw down label, defined relative to the section-specific cell-type mean (\cref{eq:state}). For predicted probability $p_{ig}$ of upregulation, the loss for one entry is
\begin{equation}
\ell_{ig}=-y_{ig}\log p_{ig}-(1-y_{ig})\log(1-p_{ig}).
\label{eq:ceilingloss}
\end{equation}
These classifiers use all eligible raw labels without GITIII or spillover selection. The GITIII classifier is a separate fit from the regression model used to generate filtered labels in \cref{app:labels}.

\paragraph{Checkpoint selection.}
For each study and training run, we select the checkpoint of each classifier with the highest corrected AUROC on the 20\% validation split. We use this same checkpoint for both \cref{tab:zeroshot,tab:allcellbaselines}. The validation cells used to select the checkpoint also supply the baseline scores in \cref{tab:zeroshot}.

\paragraph{Matched evaluation.}
In panel A of \cref{tab:allcellbaselines}, we score frozen CS2 and the four classifiers on identical validation cell--gene entries. The classifiers used these cells for checkpoint selection. CS2 used the entire study for evaluation only. Panel B reports the four classifiers on training and validation cells combined, including cells used for fitting. The corresponding raw CS2 scores appear in \cref{tab:zeroshot}.

\paragraph{Pooling across studies.}
Within each panel, we retain only (section, cell type, gene) groups containing both raw labels. For study $d$, let $W_d$ count the entries in these groups and $A_d$ denote their corrected AUROC. We pool each replicate as $\sum_d W_d A_d / \sum_d W_d$ (\cref{eq:corrected}). The study weights in panel A can vary across validation splits.

\begin{table}[H]
\centering
\caption{Corrected AUROC on raw labels (mean $\pm$ SD over three training/validation splits for GITIII and NCEM and three checkpoints for zero-shot CS2). See \cref{tab:zeroshot} for CS2 on all eligible cells.}
\label{tab:allcellbaselines}
\small
\setlength{\tabcolsep}{3pt}
\renewcommand{\arraystretch}{1.12}
\begin{tabular*}{0.92\linewidth}{@{\extracolsep{\fill}}lrrrrr@{}}
\toprule
\multicolumn{6}{@{}l}{\emph{A. Validation cells only}} \\
Study & GITIII & NCEM-linear & NCEM-MLP & NCEM-GCN & CS2 \\
\midrule
Ovarian cancer & \auc{0.6284}{0.0001} & \auc{0.5527}{0.0003} & \auc{0.5905}{0.0017} & \auc{0.5939}{0.0011} & \auc{0.5779}{0.0008} \\
IPF lung & \auc{0.6078}{0.0003} & \auc{0.5662}{0.0003} & \auc{0.5684}{0.0004} & \auc{0.5752}{0.0005} & \auc{0.5812}{0.0006} \\
J-pouch & \auc{0.5828}{0.0008} & \auc{0.5338}{0.0004} & \auc{0.5520}{0.0014} & \auc{0.5533}{0.0007} & \auc{0.5627}{0.0007} \\
Fibrotic liver & \auc{0.5967}{0.0001} & \auc{0.5313}{0.0011} & \auc{0.5509}{0.0019} & \auc{0.5602}{0.0021} & \auc{0.5385}{0.0002} \\
NSCLC & \auc{0.5989}{0.0001} & \auc{0.5363}{0.0000} & \auc{0.5563}{0.0000} & \auc{0.5637}{0.0003} & \auc{0.5816}{0.0004} \\
\midrule
\textit{Pooled} & \auc{0.6141}{0.0001} & \auc{0.5473}{0.0003} & \auc{0.5755}{0.0010} & \auc{0.5801}{0.0005} & \auc{0.5754}{0.0005} \\
\midrule
\end{tabular*}\par
\begin{tabular*}{0.92\linewidth}{@{\extracolsep{\fill}}lrrrr@{}}
\multicolumn{5}{@{}l}{\emph{B. All eligible cells (training and validation combined)}} \\
Study & GITIII & NCEM-linear & NCEM-MLP & NCEM-GCN \\
\midrule
Ovarian cancer & \auc{0.6397}{0.0000} & \auc{0.5669}{0.0000} & \auc{0.5989}{0.0002} & \auc{0.6027}{0.0001} \\
IPF lung & \auc{0.6223}{0.0004} & \auc{0.6148}{0.0001} & \auc{0.6174}{0.0009} & \auc{0.5953}{0.0010} \\
J-pouch & \auc{0.6065}{0.0002} & \auc{0.5561}{0.0001} & \auc{0.5657}{0.0003} & \auc{0.5639}{0.0006} \\
Fibrotic liver & \auc{0.6061}{0.0005} & \auc{0.5368}{0.0001} & \auc{0.5623}{0.0007} & \auc{0.5706}{0.0007} \\
NSCLC & \auc{0.6199}{0.0005} & \auc{0.5654}{0.0004} & \auc{0.5724}{0.0005} & \auc{0.5759}{0.0010} \\
\midrule
\textit{Pooled} & \auc{0.6290}{0.0001} & \auc{0.5688}{0.0000} & \auc{0.5905}{0.0001} & \auc{0.5913}{0.0001} \\
\bottomrule
\end{tabular*}
\end{table}

\paragraph{Sensitivity to individual test studies.}
To check whether one large study drives the result, we averaged the five study scores in \cref{tab:zeroshot} with equal weight and repeated the calculation after omitting each study in turn. Using the displayed scores, the mean raw AUROC was $0.5678$ across five studies and ranged from $0.5645$ to $0.5750$ when we omitted one study. The corresponding filtered mean was $0.7944$ (range $0.7798$--$0.8185$). We varied only the composition of the test set. All five studies remained excluded from spatial post-training.

\end{document}